\documentclass{article}
\usepackage[utf8]{inputenc}
\usepackage[T1]{fontenc}
\usepackage[a4paper,margin=2.5cm]{geometry}
\usepackage{amsmath,amsfonts}
\usepackage{amsthm}
\allowdisplaybreaks
\usepackage{algorithm}
\usepackage{algpseudocode}
\usepackage{url}
\usepackage{float}
\usepackage{xspace}
\usepackage{tcolorbox,enumitem,ragged2e,booktabs}
\usepackage{tikz}
\usetikzlibrary{arrows.meta,calc}
\makeatletter

\definecolor{ink}{HTML}{26272F}
\definecolor{paper}{HTML}{FFFDF6}
\definecolor{daywash}{HTML}{F8D95C}      
\definecolor{nightwash}{HTML}{9ED2F0}    
\definecolor{chargewash}{HTML}{8ACB6B}   
\definecolor{dischargewash}{HTML}{D890E8}
\definecolor{tred}{HTML}{D8554C}
\definecolor{tblue}{HTML}{5C7FDA}
\definecolor{tgreen}{HTML}{74BE5E}
\definecolor{tyellow}{HTML}{F0BC35}
\definecolor{tcyan}{HTML}{6DC5E8}
\definecolor{tpurple}{HTML}{A27BD8}
\definecolor{redmark}{HTML}{D23B3B}      
\definecolor{tbrown}{HTML}{B98B5E}
\definecolor{tgrey}{HTML}{9C9CA8}
\newcommand{\aqmul}{1}
\tikzset{invisible/.style={opacity=0,text opacity=0}, visible on/.style={alt={#1{}{invisible}}}, alt/.code args={<#1>#2#3}{\alt<#1>{\pgfkeysalso{#2}}{\pgfkeysalso{#3}}}, vis/.code args={<#1>}{\alt<#1>{\renewcommand{\aqmul}{1}\pgfkeysalso{opacity=1,text opacity=1}}{\renewcommand{\aqmul}{0}\pgfkeysalso{opacity=0,text opacity=0}}}, unvis/.code args={<#1>}{\alt<#1>{\renewcommand{\aqmul}{0}\pgfkeysalso{opacity=0,text opacity=0}}{\renewcommand{\aqmul}{1}\pgfkeysalso{opacity=1,text opacity=1}}}}

\tikzset{ink/.style={draw=ink, line width=1.35pt, line cap=round, line join=round}, thin ink/.style={ink, line width=.85pt}, inkarrow/.style={ink, -{Latex[round,length=2.6mm,width=2.4mm]}}, inkdarrow/.style={ink, {Latex[round,length=2.2mm,width=2mm]}-{Latex[round,length=2.2mm,width=2mm]}}, redarrow/.style={inkarrow, draw=redmark}, reddarrow/.style={inkdarrow, draw=redmark}, dotline/.style={ink, line width=1pt, dash pattern=on .01pt off 3pt}, lbl/.style={text=ink, inner sep=1.5pt, font=\small}, lbls/.style={text=ink, inner sep=1pt, font=\footnotesize}, lblb/.style={text=ink, inner sep=2pt, font=\large}, redlbl/.style={text=redmark, inner sep=1pt, font=\small}}

\newcommand{\aqpale}{1}
\newcommand{\aqsetpale}[1]{\renewcommand{\aqpale}{#1}}
\newcommand{\wash}[3][]{\pgfmathsetmacro{\aq@aa}{.75*\aqpale*\aqmul}\begin{scope}[#1] \fill[fill=#3, fill opacity=\aq@aa] #2; \end{scope}}
\newcommand{\task}[6][]{\wash[#1]{($(#2,#3)+(.035,.07)$) rectangle ($(#4,#5)-(.035,.07)$)}{#6}}
\newcommand{\taskspan}[6][]{\gdef\aq@sum{0}\foreach \aq@w/\aq@c in {#6}{\pgfmathsetmacro{\aq@t}{\aq@sum+\aq@w}\xdef\aq@sum{\aq@t}}\xdef\aq@cx{#2}\foreach \aq@w/\aq@c in {#6}{\pgfmathsetmacro{\aq@nx}{\aq@cx+(#3-#2)*\aq@w/\aq@sum}\task[#1]{\aq@cx}{#4}{\aq@nx}{#4+#5}{\aq@c}\xdef\aq@cx{\aq@nx}}}
\newcommand{\machinegrid}[6][]{\pgfmathsetmacro{\aq@gh}{(#5-#3)/#6}\begin{scope}[#1] \foreach \aq@i in {0,...,#6}{\pgfmathsetmacro{\aq@gy}{#3+\aq@i*\aq@gh}\draw[ink] (#2,\aq@gy) -- (#4,\aq@gy);} \draw[ink] (#2,#3) -- (#2,#5); \draw[ink] (#4,#3) -- (#4,#5); \end{scope}}
\newcommand{\battery}[6][]{\begin{scope}[#1]\ifdim #6pt>0pt \wash{({#2+.07},{#3+.07}) rectangle ({#2+.07+(#4-.14)*#6},{#3+#5-.07})}{chargewash}\fi \draw[ink] (#2,#3) rectangle ++(#4,#5); \draw[ink] ({#2+#4},{#3+.3*#5}) -- ++(.13,0) -- ++(0,{.4*#5}) -- ++(-.13,0); \end{scope}}
\newcommand{\sun}[4][]{\begin{scope}[#1] \wash{(#2,#3) circle (#4)}{daywash} \foreach \aq@a in {0,30,...,330}{\draw[ink,line width=1.1pt] ({#2+1.3*#4*cos(\aq@a)},{#3+1.3*#4*sin(\aq@a)}) -- ({#2+1.75*#4*cos(\aq@a)},{#3+1.75*#4*sin(\aq@a)});} \end{scope}}

\makeatother
\usepackage{multirow}
\usepackage[numbers]{natbib}
\usepackage{hyperref}
\hypersetup{
    colorlinks=true,     
    linkcolor=blue,       
    citecolor=green!60!black, 
    urlcolor=cyan,        
    pdfhighlight=/N  
}
\newtheorem{theorem}{Theorem}
\newtheorem{remark}{Remark}
\newtheorem{lemma}{Lemma} 
\newtheorem{definition}{Definition} 
\newtheorem{proposition}{Proposition}
\newtheorem{corollary}{Corollary}
\newtheorem{recall}{Recall}

\newtheorem{hypothesis}{Hypothesis}
\newcommand{\pmax}{p_{\max}}
\newcommand{\ASAP}{\textsc{Asap}\xspace}
\newcommand{\problem}{\textsc{BPBattery}\xspace}
\newcommand{\algoapproxname}{\textsc{G-APTAS}\xspace}

\newcommand{\keywords}[1]{\vspace{1em}\newline\textbf{Keywords:} #1}

\title{Scheduling Independent Tasks on a Platform only Supplied by Solar Panels and a Battery}
\author{Vincent Fagnon$^1$, Imed Kacem$^2$, Giorgio Lucarelli$^2$, \\ Jean-Marc Nicod$^1$, Veronika Rehn-Sonigo$^1$\,\footnote{Authors sorted by alphabetic order.}\\[1.5ex]
{\small $^1$ Université Marie et Louis Pasteur, SUPMICROTECH, CNRS, institut FEMTO-ST,}\\
{\small F-25000 Besançon, France}\\
{\small \texttt{\{vincent.fagnon, jean-marc.nicod, veronika.sonigo\}@femto-st.fr}}\\[0.5ex]
{\small $^2$ Université de Lorraine, LCOMS, F-57000 Metz, France}\\
{\small \texttt{\{imed.kacem, giorgio.lucarelli\}@univ-lorraine.fr}}}

\date{}

\begin{document}

\maketitle

\begin{abstract}
Powering computing platforms with renewable energy only is a way to reduce their carbon footprint. However, renewable energy is intermittent by nature: solar panels, for instance, produce energy only during the day, when machines can run. This paper addresses the non-preemptive scheduling of independent tasks on identical machines supplied only by solar panels and by a battery, with the objective of minimizing the number of day/night phases needed to complete all the tasks. Without battery, a task has to be completed before the end of the day, and the problem is Bin Packing. Since the tasks cannot be interrupted, part of the energy produced at the end of each day is usually wasted; a battery stores this energy and thus relaxes the problem. The battery is viewed as a resource augmentation: the algorithms may use it, but they are compared to the optimum without battery. A mixed integer linear program is given for a general battery, and a complexity map is drawn according to the capacity of the battery, its efficiency and the number of machines. With a lossy battery, the battery does not help in the worst case, whatever its capacity: no polynomial algorithm has an absolute approximation ratio below 3/2 on one machine, or below 2 on a fixed number of at least two machines, unless P=NP, and these bounds are reached by an algorithm that ignores the battery. With a lossless battery, we propose an optimal greedy algorithm using a \emph{large} battery capacity, and, for any capacity that is a constant fraction of the day, polynomial algorithms whose ratio against the optimum without battery is arbitrarily close to 1.
\end{abstract}

\newpage

\section{Introduction}\label{sec:intro}

\paragraph{Context} 
The energy and ecological transition calls for a massive shift from
fossil fuels to renewable energy sources. Digital infrastructures are
part of the problem: the information and communication technology
sector has a significant and growing share of the global electricity
consumption and greenhouse gas emissions~\cite{MalmodinLBL24}. Data
centers alone consumed about 415\,TWh in 2024, i.e., about 1.5\,\% of
the global electricity consumption, and the International Energy
Agency projects that this consumption will more than double by 2030,
to about 945\,TWh, mainly driven by artificial
intelligence~\cite{IEA25}. In the United States, the consumption of
data centers is expected to double or triple between 2023 and
2028~\cite{ShehabiLBNL24}. At the facility level, the 403 largest
(hyperscale) data centers of the United States accounted for about
1.8\,\% of the national electricity consumption between May 2024 and
April 2025, and for about 26 million tonnes of CO$_2$
emissions~\cite{GuidiHyperscale26}. Efficiency gains have long limited
this growth~\cite{MasanetSLSK20}, but they are no longer sufficient,
and reducing the carbon footprint of data centers now also requires
changing their energy supply~\cite{RostirollaSurvey22,
  siddaiah2016review}.  A natural goal is then to power computing
platforms with renewable energy only, for instance with solar panels
installed on site and a local storage, as studied in the DATAZERO
project~\cite{PiersonDATAZERO19,HaddadDNPPRSV21}; such autonomous
platforms raise a trade-off between grid independence and the cost of
the energy infrastructure~\cite{GnibgaBO23}.  Renewable energy is,
however, intermittent by nature. Solar panels produce energy only
during the day, and the power available to run the machines varies
over time. A platform supplied only by solar panels must therefore
adapt its workload to the production: machines can run only when
energy is available.

This adaptation is easy when tasks can be interrupted: a task can be
suspended when the production stops and resumed when it comes back, so
that all the energy produced is used. It is much harder when tasks
cannot be interrupted, which is the case of many computing jobs, e.g.,
jobs that cannot be checkpointed, or whose checkpointing is too
costly. A non-preemptive task can only start if enough energy is
available to complete it. As a consequence, at the end of each day,
part of the production is usually wasted: the remaining daylight is
too short to run any of the remaining tasks, and the energy produced
during this time is lost.\\

\paragraph{Motivation}
A battery is the natural way to avoid this waste. The produced energy that
the machines do not use during the day is stored, and it is used later
to complete tasks that overflow the end of the day. From the
scheduling point of view, the battery relaxes the constraints of the
problem: any schedule that is feasible without battery remains
feasible with a battery, and the battery may allow better
schedules. The question addressed in this paper is whether, and how
much, a battery helps, depending on its characteristics. A battery is
defined by its capacity, which may be small or large, and by its
efficiency: a real battery loses part of the energy when it is charged
and when it is discharged. 

To answer this question, we view the battery as a resource
augmentation~\cite{KalyanasundaramP00,PhillipsSTW97}: our algorithms
may use the battery, but their output is compared to $OPT_0$, the
optimum of the same instance \emph{without} battery. Without battery,
a task can only run during the day, so the problem is exactly
\textsc{Bin Packing} (each day of each machine is a bin), and no
polynomial algorithm has an approximation ratio below $\frac32$ unless
$\mathrm P=\mathrm{NP}$. The battery helps if it allows to go below
this barrier. 

Since the answer depends on the capacity and on the efficiency of the
battery, as well as on the number of machines, we study all the cases. We also
draw a complete map of the complexity of the problem according to
these three parameters.\\

\paragraph{Contributions}
We consider the non-preemptive scheduling of independent tasks on $m$
identical machines supplied only by solar panels and by a battery, and
we minimize the number of day/night phases needed to complete all the
tasks. Our contributions are the following: (1) We define the problem
for a general battery, with a capacity $B$ and charge and discharge
efficiencies $\eta_c$ and $\eta_d$, and we give a mixed integer linear
programming formulation (Section~\ref{sec:problem}); (2) We draw the
complexity map of the problem according to the capacity of the
battery, its efficiency and the number of machines
(Section~\ref{sec:map}); (3) With a lossy battery ($\eta<1$), we show
that the battery does not help in the worst case, whatever its
capacity: the problem is NP-hard even when the optimum uses two phases
on one machine, or a single phase on $m\geq 2$ machines. Hence no
polynomial algorithm has a ratio below $\frac{3}{2}$ for one machine, or
below $2$ for a fixed number $m\geq2$ of machines, unless
$\mathrm P=\mathrm{NP}$, even against $OPT_0$. These bounds are tight:
they are reached by an algorithm that ignores the battery
(Section~\ref{sec:approx-loss}); (4) With a lossless battery
($\eta=1$), the capacity of the battery is the key parameter. With a
large enough battery, the greedy algorithm named \ASAP is optimal
and runs in polynomial time (Section~\ref{sec:asap}). With a small
battery, we give approximation algorithms whose ratio against $OPT_0$
is $1+\varepsilon+\frac{1}{k+1}$ on one machine, where the number $k$ of
guesses is chosen by the user, and $1+\varepsilon+\frac{1}{T}$ for a fixed
number of machines. These ratios are arbitrarily close to $1$: a
battery, even small, breaks the barriers of \textsc{Bin Packing}
(Section~\ref{sec:approx}).\\

\paragraph{Related work}
Our work lies at the crossroads of three lines of research.

\emph{Data centers supplied by renewable energy.}
The integration of renewable energy in data centers has mainly been
studied from a system point of view~\cite{RostirollaSurvey22}. Some
works shift a delay-tolerant workload towards the periods when green
or low-carbon energy is available, either in a single
data center~\cite{GoiriGreenSlot11} or at the scale of a cloud
provider~\cite{WiesnerBSGT21,RadovanovicCarbon21}, or scale the
resources of elastic jobs with the carbon intensity of the
grid~\cite{HanafyCarbonScaler23}. These approaches keep the grid as a
backup and rely on heuristics. The DATAZERO
project~\cite{PiersonDATAZERO19} goes further and considers data
centers supplied solely by renewable sources and local storage; the
sizing of such standalone platforms~\cite{HaddadDNPPRSV21} and the cost
of their autonomy~\cite{GnibgaBO23} have been studied, but without
worst-case guarantees on the schedule of the tasks.

\emph{Scheduling under a time-varying energy supply.}
Without battery, a machine supplied by solar panels is unavailable
during the night, so our problem is a scheduling problem with
non-availability periods and non-resumable tasks~\cite{Schmidt00}.
Kassab et al.\ schedule independent tasks on a multi-core machine under
a time-varying power envelope~\cite{KassabNPR17,KassabNPR21} with
heuristics. On the theoretical side, Schieber et al.\ maximize the
throughput of real-time jobs on a device that harvests its
energy~\cite{SchieberSV23}, Lechowicz et al.\ give optimal online
algorithms for carbon-aware load shifting when jobs can be paused and
resumed~\cite{LechowiczCZBHWS23}, and Kumar et al.\ schedule jobs 
on machines whose battery must be recharged~\cite{KumarNPG26}. 
The closest work is that of Bredereck et al.~\cite{BredereckFH26}, who
also schedule non-preemptive jobs with an energy forecast and a battery
with charge and discharge losses. Each job has a time window, and they
decide whether all the jobs can be executed without external energy. They
study the classical and parameterized complexity of this problem according
to the flexibility of the jobs, and they minimize the external energy with
an integer linear program. Our problem differs in three ways: (1) our
tasks have no time window and the horizon is not given: we minimize the
number of phases, on a bounded number of machines and without any external
energy; (2) we look for approximation algorithms and inapproximability
bounds; (3) the capacity and the efficiency of the battery are the
parameters of our complexity map, whereas all their hardness proofs but one
do not use the battery.
In a preliminary version of this work, we studied a single machine with a 
lossy or a lossless battery~\cite{FagnonKLNS26}. To the best of our
knowledge, no previous work gives a complete complexity map of
non-preemptive scheduling with a battery of bounded capacity and
efficiency.

\emph{Bin Packing, makespan scheduling and resource augmentation.}  As
mentioned before, without battery, our problem is \textsc{Bin
  Packing}, each day of each machine being a bin. \textsc{Bin Packing}
is NP-hard by a reduction from \textsc{Partition}, and no polynomial
algorithm has an \emph{absolute} ratio below $3/2$ unless $\mathrm P=\mathrm{NP}$~\cite{GareyJ79}.

First Fit Decreasing (\textsc{FFD}) reaches this ratio~\cite{Simchilevi94}, and it uses at most $\frac{11}{9} BP+ \frac{6}{9}$ bins, which is tight~\cite{Johnson74, Dosa07}. The barrier of $3/2$ holds only for small optima: asymptotic schemes use $(1+\varepsilon)BP+g(\varepsilon)$ bins~\cite{VegaL81}. Vazirani proved~\cite[Theorem 9.3]{AAVazirani} that the additive term can be taken equal to 1. Karmarkar and Karp reach $BP+O(\log^2 BP)$ bins in deterministic polynomial time~\cite{KarmarkarK82}, and Hoberg and Rothvoss reach $BP+O(\log BP)$ with a randomized algorithm~\cite{HobergR17}.
Our approximation algorithms for small batteries follow the \emph{dual approximation} approach of Hochbaum and Shmoys~\cite{HochbaumS87}. We guess the number $x$ of phases, and we use the classical schemes for makespan minimization on identical machines,
$P||C_{\max}$~\cite{Graham69, Sahni76, HochbaumS87, JansenKV20}, to pack the tasks into $x$ days. Either this succeeds and the small battery absorbs the excess, or it proves that the optimal without battery is larger than $x$. This is close in spirit to \emph{bin stretching}~\cite{AzarR01}, an online problem in which the algorithm knows the number of bins of an optimal packing, but may overpack them slightly. The lower bounds known for this problem~\cite{GabayBK17,BohmS22} concern online algorithms, whereas ours is offline: it certifies, for a given instance, that $x$ days are not enough.

Finally, comparing an algorithm that uses a resource to the optimal
one that does not use it is the principle of resource augmentation
approach~\cite{KalyanasundaramP00, PhillipsSTW97}. Here, the extra
resource is a battery, and we ask how large and how efficient it
must be to break the barriers of \textsc{Bin Packing}.\\

The rest of the paper is organized as follows: Section~\ref{sec:problem} 
defines the problem, notations, objectives and gives its MILP formulation. Section~\ref{sec:simplified} states the simplified setting in which our 
theoretical results hold. Section~\ref{sec:map} summarizes our results 
in a complexity map. Section~\ref{sec:approx-loss} studies 
the lossy battery, and Section~\ref{sec:noloss} the lossless battery, 
for a large and for a small capacity. 
Section~\ref{sec:conclusion} concludes the paper and gives some perspectives.

\newpage
\section{Problem statement}\label{sec:problem}

\definecolor{torange}{HTML}{E88A3C}
\newcommand{\tu}{.27}
\newcommand{\rh}{.5}
\newcommand{\gtask}[5]{%
  {\aqsetpale{.85}%
   \wash{({\tu*#1+.035},{#3+.07}) rectangle ({\tu*#2-.035},{#3+\rh-.07})}{#4}}%
  \node[lbls] at ({\tu*(#1+#2)/2},{#3+\rh/2}) {#5};}
\newcommand{\gidle}[3]{%
  \wash{({\tu*#1+.035},{#3+.07}) rectangle ({\tu*#2-.035},{#3+\rh-.07})}{chargewash}}
\newcommand{\gover}[4]{%
  \wash{({\tu*#1+.035},{#3+.07}) rectangle ({\tu*#2-.035},{#3+\rh-.07})}{dischargewash}%
  \node[lbls] at ({\tu*(#1+#2)/2},{#3+\rh/2}) {#4};}
\newcommand{\gtaskover}[6]{%
  {\aqsetpale{.85}%
   \wash{({\tu*#1+.035},{#4+.07}) rectangle ({\tu*#2},{#4+\rh-.07})}{#5}}%
  \wash{({\tu*#2},{#4+.07}) rectangle ({\tu*#3-.035},{#4+\rh-.07})}{dischargewash}%
  \node[lbls] at ({\tu*(#1+#3)/2},{#4+\rh/2}) {#6};}
\newcommand{\gtaskpre}[6]{%
  \wash{({\tu*#1+.035},{#4+.07}) rectangle ({\tu*#2},{#4+\rh-.07})}{dischargewash}%
  {\aqsetpale{.85}%
   \wash{({\tu*#2},{#4+.07}) rectangle ({\tu*#3-.035},{#4+\rh-.07})}{#5}}%
  \node[lbls] at ({\tu*(#1+#3)/2},{#4+\rh/2}) {#6};}

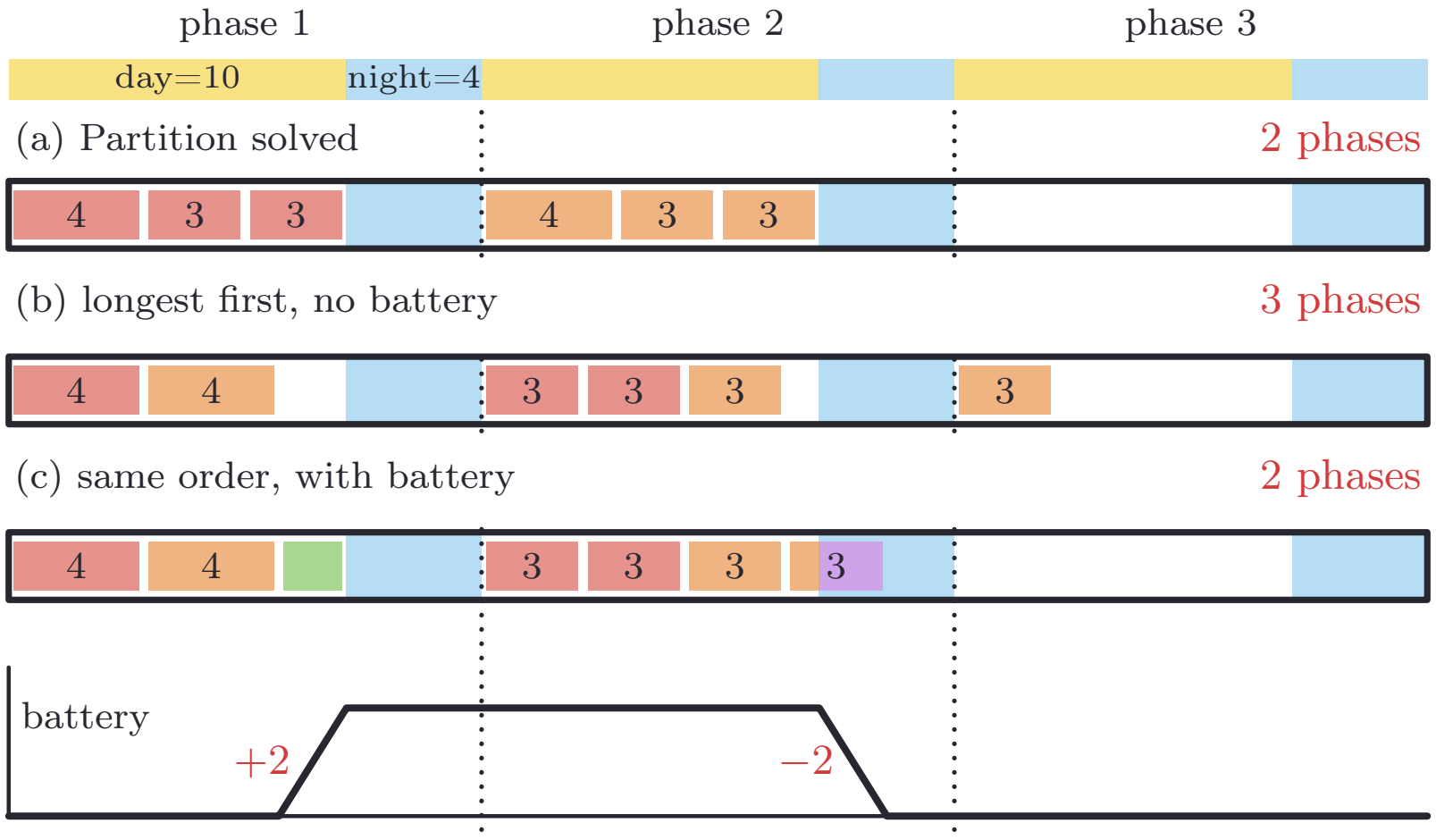
\begin{figure}[h]
\centering
\begin{tikzpicture}[x=1cm, y=1cm]
  \pgfmathsetseed{23}
  \renewcommand{\tu}{.25}
  \foreach \k in {0,1,2}{
    \wash{({\tu*14*\k},5.7) rectangle ({\tu*(14*\k+10)},6.0)}{daywash}
    \wash{({\tu*(14*\k+10)},5.7) rectangle ({\tu*14*(\k+1)},6.0)}{nightwash}
    \wash{({\tu*(14*\k+10)},4.6) rectangle ({\tu*14*(\k+1)},5.1)}{nightwash}
    \wash{({\tu*(14*\k+10)},3.3) rectangle ({\tu*14*(\k+1)},3.8)}{nightwash}
    \wash{({\tu*(14*\k+10)},2.0) rectangle ({\tu*14*(\k+1)},2.5)}{nightwash}
    \node[lbls] at ({\tu*(14*\k+7)},6.25) {phase \the\numexpr\k+1\relax};
  }
  \node[lbls, font=\scriptsize] at ({\tu*5},5.85) {day=10};
  \node[lbls, font=\scriptsize] at ({\tu*12},5.85) {night=4};
  \foreach \k in {1,2}{
    \draw[dotline] ({\tu*14*\k},4.55) -- ({\tu*14*\k},5.7);
    \draw[dotline] ({\tu*14*\k},3.25) -- ({\tu*14*\k},3.85);
    \draw[dotline] ({\tu*14*\k},.3)   -- ({\tu*14*\k},2.55);
  }
  \node[lbls, anchor=west] at (0,5.4) {(a) Partition solved};
  \node[redlbl, anchor=east] at ({\tu*42},5.4) {2 phases};
  \draw[ink] (0,4.6) rectangle ({\tu*42},5.1);
  \gtask{0}{4}{4.6}{tred}{4}    \gtask{4}{7}{4.6}{tred}{3}    \gtask{7}{10}{4.6}{tred}{3}
  \gtask{14}{18}{4.6}{torange}{4} \gtask{18}{21}{4.6}{torange}{3} \gtask{21}{24}{4.6}{torange}{3}
  \node[lbls, anchor=west] at (0,4.2) {(b) longest first, no battery};
  \node[redlbl, anchor=east] at ({\tu*42},4.2) {3 phases};
  \draw[ink] (0,3.3) rectangle ({\tu*42},3.8);
  \gtask{0}{4}{3.3}{tred}{4}      \gtask{4}{8}{3.3}{torange}{4}
  \gtask{14}{17}{3.3}{tred}{3}    \gtask{17}{20}{3.3}{tred}{3}    \gtask{20}{23}{3.3}{torange}{3}
  \gtask{28}{31}{3.3}{torange}{3}
  \node[lbls, anchor=west] at (0,2.9) {(c) same order, with battery};
  \node[redlbl, anchor=east] at ({\tu*42},2.9) {2 phases};
  \draw[ink] (0,2.0) rectangle ({\tu*42},2.5);
  \gtask{0}{4}{2.0}{tred}{4}      \gtask{4}{8}{2.0}{torange}{4}   \gidle{8}{10}{2.0}
  \gtask{14}{17}{2.0}{tred}{3}    \gtask{17}{20}{2.0}{tred}{3}    \gtask{20}{23}{2.0}{torange}{3}
  \gtaskover{23}{24}{26}{2.0}{torange}{3}
  \draw[thin ink] (0,.4) -- ({\tu*42},.4);
  \draw[thin ink] (0,.4) -- (0,1.5);
  \node[lbls, anchor=south west] at (.05,.95) {battery};
  \draw[ink, line width=1.5pt] (0,.4) -- ({\tu*8},.4) -- ({\tu*10},1.2)
        -- ({\tu*24},1.2) -- ({\tu*26},.4) -- ({\tu*42},.4);
  \node[redlbl, anchor=east, inner sep=1pt] at ({\tu*8.5},.8) {$+2$};
  \node[redlbl, anchor=east, inner sep=1pt] at ({\tu*24.6},.8) {$-2$};
\end{tikzpicture}
\caption{Partition on one machine ($D=10$, tasks $4,4,3,3,3,3$, total $2D$). The red
tasks and the orange tasks each fill a day exactly, but finding these two sets is
Partition. (a)~If we find them: 2 phases. (b)~Otherwise, a list algorithm (here longest
task first) wastes idle time: 3 phases. (c)~With a perfect battery the same list needs
2 phases: the idle time of day~1 (green) charges the battery, which supplies the overflow
into night~2 (violet).}
\label{fig:partition}
\end{figure}

\begin{figure}[t]
\centering
\begin{tikzpicture}[x=1cm, y=1cm]
  \pgfmathsetseed{23}
  \renewcommand{\tu}{.29}
  \foreach \k in {0,1,2}{
    \wash{({\tu*12*\k},5.0) rectangle ({\tu*(12*\k+8)},5.3)}{daywash}
    \wash{({\tu*(12*\k+8)},5.0) rectangle ({\tu*12*(\k+1)},5.3)}{nightwash}
    \wash{({\tu*(12*\k+8)},3.4) rectangle ({\tu*12*(\k+1)},4.4)}{nightwash}
    \wash{({\tu*(12*\k+8)},1.75) rectangle ({\tu*12*(\k+1)},2.75)}{nightwash}
    \node[lbls] at ({\tu*(12*\k+6)},5.55) {phase \the\numexpr\k+1\relax};
  }
  \node[lbls, font=\scriptsize] at ({\tu*4},5.15) {day=8};
  \node[lbls, font=\scriptsize] at ({\tu*10},5.15) {night=4};
  \foreach \k in {1,2}{\draw[dotline] ({\tu*12*\k},.3) -- ({\tu*12*\k},5.0);}
  \node[lbls, anchor=west] at (0,4.7) {(a) without battery};
  \node[redlbl, anchor=east] at ({\tu*36},4.7) {3 phases};
  \draw[ink] (0,3.4) rectangle ({\tu*36},4.4);
  \draw[ink] (0,3.9) -- ({\tu*36},3.9);
  \foreach \y in {3.4,3.9}{
    \gtask{0}{3}{\y}{tred}{3}   \gtask{3}{6}{\y}{tred}{3}
    \gtask{12}{15}{\y}{tred}{3} \gtask{15}{18}{\y}{tred}{3}
    \gtask{24}{27}{\y}{tred}{3}
  }
  \node[lbls, anchor=west] at (0,3.08) {(b) with battery};
  \node[redlbl, anchor=east] at ({\tu*36},3.08) {2 phases};
  \draw[ink] (0,1.75) rectangle ({\tu*36},2.75);
  \draw[ink] (0,2.25) -- ({\tu*36},2.25);
  \foreach \y in {1.75,2.25}{
    \gtask{0}{3}{\y}{tred}{3}   \gtask{3}{6}{\y}{tred}{3}   \gidle{6}{8}{\y}
    \gtask{12}{15}{\y}{tred}{3} \gtask{15}{18}{\y}{tred}{3}
    \gtaskover{18}{20}{21}{\y}{tred}{3}
  }
  \draw[thin ink] (0,.4) -- ({\tu*36},.4);
  \draw[thin ink] (0,.4) -- (0,1.5);
  \node[lbls, anchor=south west] at (.05,.95) {battery};
  \draw[ink, line width=1.5pt] (0,.4) -- ({\tu*6},.4) -- ({\tu*8},1.4)
        -- ({\tu*20},1.4) -- ({\tu*21},.9) -- ({\tu*36},.9);
  \node[redlbl, anchor=east, inner sep=1pt] at ({\tu*6.6},.9) {$+4\eta_c$};
  \node[redlbl, anchor=east, inner sep=1pt] at ({\tu*19.8},1.15) {$-2/\eta_d$};
\end{tikzpicture}
\caption{Identical tasks (length 3) on $m=2$ machines (the two rows). Overflowing into the night (violet) discharges the battery, idle time (green) charges it.
Without battery~(a) only two tasks fit per machine and day: 10 tasks need 3 phases. 
With a real battery~(b) the idle time of day~1 (green) charges the battery ($+4\eta_c$), which supplies the overflow of day~2 into the night (violet, $-2/\eta_d$): 2 phases.}
\label{fig:uniform}
\end{figure}
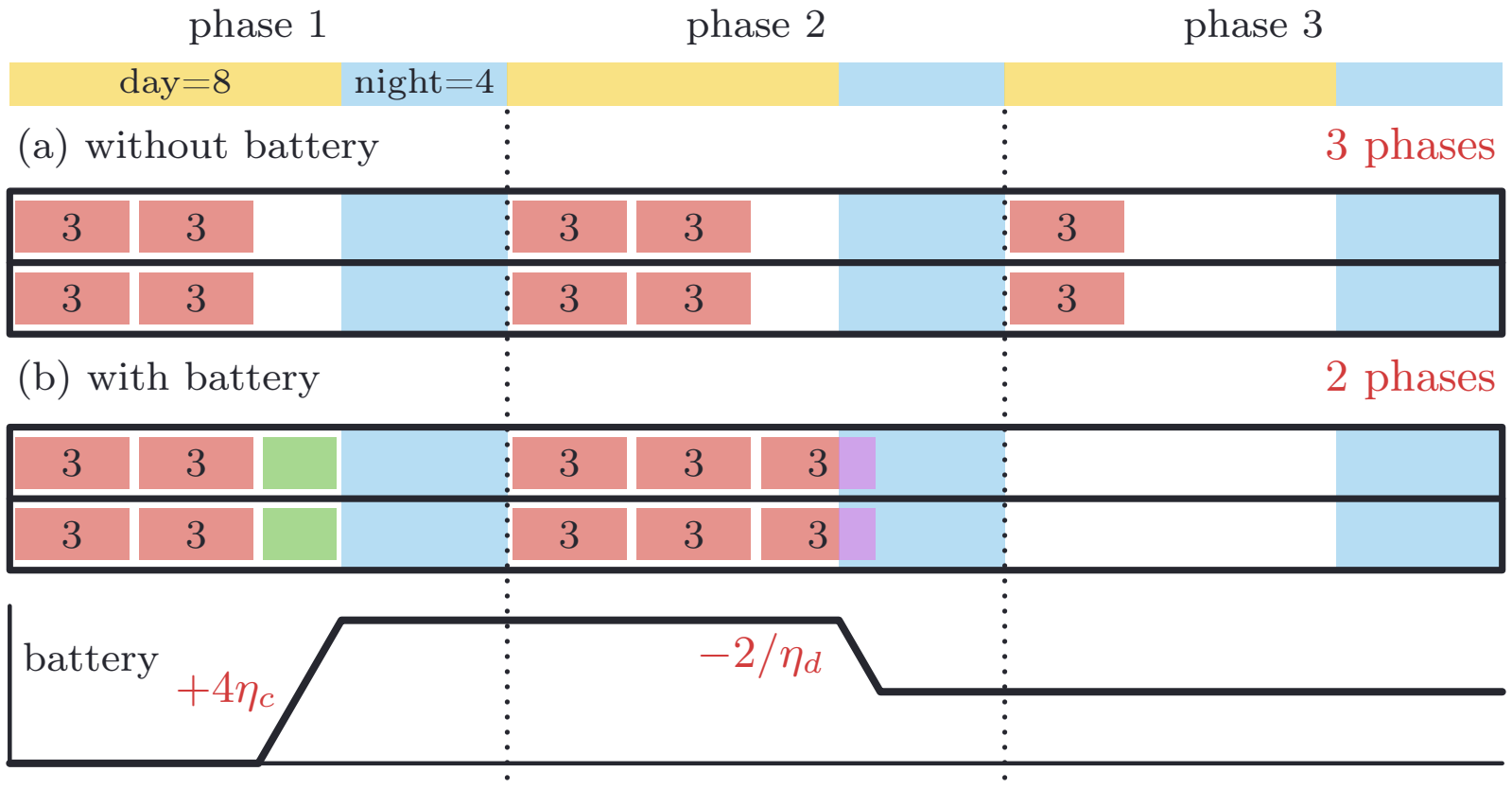

This section presents the model, the objectives and the notation used throughout the paper, and introduces an exact MILP formulation of the problem. The notation is summarized in Table~\ref{tab:notation_one_machine_pb}.
We schedule a bag of independent, non-preemptive tasks on an HPC set $\mathcal{M}$ of identical machines. The platform is supplied by renewable energy, which is intermittent by nature: the power available to run the machines changes over time, and the number of machines that can run at the same time changes with it. A battery stores the energy produced that the machines do not use, and gives it back when the production is not sufficient. The battery thus extends the periods during which tasks can run, which matters because a task cannot be interrupted once it has been started. In the extreme case, when there is no production and the battery is empty, the whole platform is switched off. Figure~\ref{fig:partition} gives a motivating example. Without a battery all the tasks can be completed within two phases (day plus night) by solving \textit{Partition} problem. If such a partition is not found, an additional phase is needed. Adding a battery to store the energy that would have been wasted otherwise allows the workload to be completed during the night without starting an extra period. 

A real battery loses part of the energy when it is charged and when it is discharged. The general model keeps these losses, with a charge efficiency $\eta_c\leq 1$ and a discharge efficiency $\eta_d\leq 1$. We also study the ideal lossless battery ($\eta_c=\eta_d=1$). This case is not realistic, but it isolates the effect of the battery capacity, while the lossy case shows the effect of the losses. The two cases lead to very different results in terms of complexity and approximation (Sections~\ref{sec:approx-loss} and~\ref{sec:noloss}). Figure~\ref{fig:uniform} illustrates again the benefit of adding a battery to the platform even in the real context where the efficiency of the battery does not equal to 1.

Section~\ref{sec:simplified} then states the simplified setting in which the theoretical results of the paper hold.

\subsection{Model}\label{sec:framework}

We consider a set $\mathcal{T}$ of $n$ independent, non-preemptive tasks that should be scheduled on a set $\mathcal{M}$ of $m$ identical machines.
Each task $j \in \mathcal{T}$ is characterized by a processing time $p_j$.

A machine needs a constant power $P$ to run.
The platform is supplied by solar panels; electrical power is therefore only available when the sun is shining.
In order to formalize this, we assume that the time horizon consists of at least $\bar{K}$ alternating periods: a \textit{daylight period} during which solar energy is produced at a constant power $mP$, and a \textit{night period} during which no energy is produced.
In other words, during daylight the production exactly covers the needs of the $m$ machines of the platform.
Let $D_k$ and $N_k$ be the durations of the $k$-th daylight period and of the $k$-th night period, respectively.
We call \textit{phase} $k$ the pair made of the $k$-th daylight period and the $k$-th night period, in this order; i.e., the horizon starts with a daylight period. 
The following hypothesis~\ref{as:maxtask} bounds the task durations:

\begin{hypothesis}\label{as:maxtask}
For every task $j\in\mathcal T$, $p_j\leq D_k$ for all $k$.
\end{hypothesis}
\noindent Indeed, without battery, a task can only run during a daylight period, so an instance can be scheduled without battery if and only if $p_{\max}\leq D_k$ (Proposition~\ref{prop:bp}). Since we consider the battery as a resource augmentation and compare the algorithms with $OPT_0$, we only consider instances that are feasible without battery. With a battery, tasks with $D_k<p_j\leq D_k+N_k$ could be scheduled; this case is out of the scope of this paper ($1\leq k\leq\Bar{K}$).\\

\begin{hypothesis}\label{as:night}
Every night period is at least as long as the biggest task, $\pmax\leq N_k$ ($1\leq k\leq\Bar{K}$).
\end{hypothesis}

\noindent The second condition only ensures that the duration of the night never limits the
use of the battery: a task started during daylight $k$ can always be
completed during night $k$, before daylight $k+1$.

A battery of capacity $\bar B$ (in Wh) is available in the platform. During the day, whenever a machine is idle for a duration $\Delta t$, the unused power $P$ charges the battery with an efficiency $\eta_c\leq 1$, so that an energy $\eta_c P\,\Delta t$ is stored: a fraction $(1-\eta_c)$ of the energy is lost while charging. When the battery is full, the unused production is lost.
During a night period, the machines can run only on the energy stored in the battery, and discharging it also incurs a loss: a machine running on the battery draws power $P/\eta_d$ from it, with $\eta_d\leq 1$.
The battery is therefore only charged during daylight and only discharged at night. Let $\bar\beta_k$ be its level (in Wh) at the end of the $k$-th daylight period, which is the maximum level reached during phase $k$, and let $\bar b_k$ be its level at the end of the $k$-th phase (i.e., at the end of the $k$-th night period). The battery is empty at the beginning of the horizon: $\bar b_0=0$.

Let $E_k^c$ be the production sent to the battery during the $k$-th daylight period (the production that is neither used by a machine nor lost because the battery is full), and let $E_k^d$ be the energy used by the machines running on the battery during the $k$-th night period. The battery level evolves over the phases as follows:
\begin{equation*}
    \bar\beta_k = \bar b_{k-1} + \eta_c \cdot E_k^c \leq \bar B,
    \qquad
    \bar b_k = \bar\beta_k - \frac{E_k^d}{\eta_d} \geq 0.
\end{equation*}

Since the power needed by a machine and the solar panel power supplied per machine are both equal to the constant $P$, these relations can be expressed in time.
Let $B=\frac{\bar B}{P}$, $\beta_k=\frac{\bar\beta_k}{P}$ and $b_k=\frac{\bar b_k}{P}$ be the execution times (on one machine) provided by a battery charge of $\bar B$, $\bar\beta_k$ and $\bar b_k$ Wh, respectively. Let $t_k^c=\frac{E_k^c}{P}$ be the total idle machine time, summed over the machines, whose production is sent to the battery during the $k$-th daylight period, and let $t_k^d=\frac{E_k^d}{P}$ be the total processing time, summed over the machines, executed on the battery during the $k$-th night period. Note that $t_k^c$ and $t_k^d$ are amounts of machine time, not durations: with $m$ machines, they can be as large as $mD_k$ and $mN_k$, respectively.
Then the evolution of the battery level, in terms of available execution time, is:
\begin{equation*}
    \beta_k = b_{k-1} + \eta_c \cdot t_k^c \leq B,
    \qquad
    b_k = \beta_k - \frac{t_k^d}{\eta_d} \geq 0,
    \qquad
    b_0 = 0.
\end{equation*}
In the rest of the paper, the battery capacity $B$ and the battery levels $\beta_k$ and $b_k$ are always expressed in time.

\subsection{Schedules and objectives}\label{sec:objectives}

A schedule assigns to each task a machine and a starting time. Let $r(t)$ be the number of machines running at time $t$ (it must be at most $m$). The schedule is \emph{feasible} if the battery level, which increases at rate $\eta_c(m-r(t))$ in daylight (until $B$ is reached) and decreases at rate $r(t)/\eta_d$ at night, remains in $[0,B]$ for all $t$. Our objective is to minimize the phase-makespan for a given $B$:

The makespan $C_{max}$ is the completion time of the last task. The \emph{phase-makespan} $K$ is the smallest $k$ such that every task is completed by the end of phase $k$ (at the end of the \textbf{night} $k$). This is the natural measure when a deadline is given in number of phases $K$.

\begin{definition}
$OPT_B(I)$ is the minimum phase-makespan on instance $I$ with battery capacity $B$, so $OPT_0(I)$ is the same without battery ($B=0$). Trivially $OPT_B\leq OPT_0$.
\end{definition}

\begin{definition}
We denote by \problem the following problem: given the tasks, the $m$ machines, the durations $D_k$ and $N_k$ and a battery $(B,\eta_c,\eta_d)$, find a feasible schedule that minimizes the phase-makespan $K$, whose optimum is $OPT_B$.
\end{definition}

\begin{table}[h]
    \centering
\begin{tabular}{|c|p{12cm}|}\hline
    $\mathcal{T}$, $n$   & set of tasks, number of tasks \\
    $\mathcal{M}$, $m$   & set of machines, number of machines \\
    $p_j$, $p_{\max}$, $\mathcal{P}$ & processing time of task $j\in\mathcal{T}$, longest task, total processing time \\
    $P$             & power needed to run one machine \\\hline
    $D_k$, $N_k$    & duration of the $k$-th daylight period and of the $k$-th night period \\
    $D$, $N$        & common durations when all periods are equal\\
    phase $k$       & the $k$-th daylight period followed by the $k$-th night period \\
    $K$, $\bar K$   & phase-makespan (number of phases used by a schedule), upper bound on $K$ \\ \hline
    $\mu$           & relative capacity, $B=\mu\cdot D$ \\
    $\bar B$, $B=\bar B/P$ & battery capacity, in Wh and in time \\
    $\eta_c$, $\eta_d$ & charge/discharge efficiency \\
    $\bar\beta_k$, $\beta_k=\bar\beta_k/P$ & battery level at the end of daylight $k$ (peak of phase $k$), in Wh and in time \\
    $\bar b_k$, $b_k=\bar b_k/P$ & battery level at the end of phase $k$ (end of night $k$), in Wh and in time \\
    $t_k^c$, $t_k^d$     & production sent to the battery in daylight $k$, resp.\ energy used by the machines running on the battery in night $k$, both 
    expressed in time, summed over the machines 
    \\ \hline
    $OPT_B$     & optimal number of phases with a battery of capacity $B$ \\
    $OPT_0$     & optimal number of phases without battery \\
    $BP(I)$ & optimum of \textsc{Bin Packing} problem using instance I (items $p_j$, bin capacity $D$)\\ \hline
\end{tabular}
    \caption{Key notations used in the model.}
    \label{tab:notation_one_machine_pb}
\end{table}

With these notations and constraints, the problem can be formulated as the following mixed integer linear program (MILP).

\newpage
\subsection{Mixed integer linear programming formulations}\label{sec:milp}
\newcommand{\milpcolor}[1]{{\color{orange!75!black}#1}}

We give below a MILP that minimizes the phase-makespan $K\leq\bar{K}$ of a schedule of the tasks of $\mathcal T$. The presented version includes losses ($\eta_c<1$ or $\eta_d<1$); the lossless version is obtained with $\eta_c=\eta_d=1$. As in Section~\ref{sec:framework}, energies are expressed in time: energy is the product of a duration and the power $P$, which is constant here.

The general version of the MILP (black and orange contraints) relies on two assumptions. First, in each phase, each machine runs its tasks one after the other from the beginning of the daylight period, possibly after completing a task started during the previous night; this is without loss of generality, since it minimizes the energy needed from the battery. Second, a task crosses at most one boundary between two phases, from the night of phase $k$ to the daylight period of phase $k+1$, and it then starts during the night. 
When $p_{\max}\leq N_k$ for every $k$, every feasible schedule can be put in this form, and the optimal value of the MILP is $OPT_B$.

The MILP considers a horizon of $\bar K$ phases, where $\bar K$ is an upper bound on its optimal value. Under Hypothesis~\ref{as:maxtask}, one can take
$\lceil n/m\rceil$ (one task per machine and per phase), or the smaller $\lceil FFD(I)/m\rceil$, where $I$ is the instance of \textsc{Bin Packing} with the same tasks and bins of capacity $\min_k\{D_k\}$).

\begin{figure}[h!]
\centering
\begin{tikzpicture}[x=1cm, y=1cm, scale=0.9]
  \pgfmathsetseed{23}
  \renewcommand{\tu}{.22}
  \foreach \k in {0,1}{
    \wash{({\tu*25*\k},6.35) rectangle ({\tu*(25*\k+20)},6.65)}{daywash}
    \wash{({\tu*(25*\k+20)},6.35) rectangle ({\tu*25*(\k+1)},6.65)}{nightwash}
    \wash{({\tu*(25*\k+20)},4.6) rectangle ({\tu*25*(\k+1)},5.6)}{nightwash}
    \wash{({\tu*(25*\k+20)},1.95) rectangle ({\tu*25*(\k+1)},2.95)}{nightwash}
    \node[lbls] at ({\tu*(25*\k+12.5)},6.9) {phase \the\numexpr\k+1\relax};
  }
  \node[lbls, font=\scriptsize] at ({\tu*10},6.5) {day=20};
  \node[lbls, font=\scriptsize] at ({\tu*22.5},6.5) {5};
  \draw[dotline] ({\tu*25},4.55) -- ({\tu*25},6.35);
  \draw[dotline] ({\tu*25},3.7)  -- ({\tu*25},4.15);
  \draw[dotline] ({\tu*25},1.9)  -- ({\tu*25},3.0);
  \draw[dotline] ({\tu*25},.85)  -- ({\tu*25},1.65);
  \node[lbls, anchor=west] at (0,5.98) {(i) OPT, with overlap};
  \node[redlbl, anchor=east] at ({\tu*50},5.98) {$B=1$};
  \draw[ink] (0,4.6) rectangle ({\tu*50},5.6);
  \draw[ink] (0,5.1) -- ({\tu*50},5.1);
  \node[lbls, anchor=east] at (-.1,5.35) {$M_1$};
  \node[lbls, anchor=east] at (-.1,4.85) {$M_2$};
  \gtask{0}{20}{5.1}{tred}{20}
  \gtaskpre{24}{25}{37}{5.1}{tbrown}{13}
  \gtaskover{37}{45}{46}{5.1}{tgrey}{9}
  \gtask{0}{19}{4.6}{torange}{19}   \gidle{19}{20}{4.6}
  \gtask{25}{44}{4.6}{torange}{19}  \gidle{44}{45}{4.6}
  \draw[thin ink] (0,3.75) -- ({\tu*50},3.75);
  \draw[thin ink] (0,3.75) -- (0,4.15);
  \node[lbls, anchor=south west] at (.08,3.8) {battery};
  \draw[ink, line width=1.5pt] (0,3.75) -- ({\tu*19},3.75) -- ({\tu*20},4.05)
        -- ({\tu*24},4.05) -- ({\tu*25},3.75) -- ({\tu*44},3.75) -- ({\tu*45},4.05)
        -- ({\tu*46},3.75) -- ({\tu*50},3.75);
  \node[redlbl, anchor=east, inner sep=1pt] at ({\tu*19.2},3.95) {$+1$};
  \node[redlbl, anchor=west, inner sep=1pt] at ({\tu*25.4},3.95) {$-1$};
  \node[redlbl, anchor=east, inner sep=1pt] at ({\tu*43.8},3.95) {$+1$};
  \node[redlbl, anchor=west, inner sep=1pt] at ({\tu*46.2},3.95) {$-1$};
  \node[lbls, anchor=west] at (0,3.35) {(ii) no overlap allowed};
  \node[redlbl, anchor=east] at ({\tu*50},3.35) {$B=2$};
  \draw[ink] (0,1.95) rectangle ({\tu*50},2.95);
  \draw[ink] (0,2.45) -- ({\tu*50},2.45);
  \node[lbls, anchor=east] at (-.1,2.7) {$M_1$};
  \node[lbls, anchor=east] at (-.1,2.2) {$M_2$};
  \gtask{0}{20}{2.45}{tred}{20}
  \gtask{25}{38}{2.45}{tbrown}{13}
  \gtaskover{38}{45}{47}{2.45}{tgrey}{9}
  \gtask{0}{19}{1.95}{torange}{19}   \gidle{19}{20}{1.95}
  \gtask{25}{44}{1.95}{torange}{19}  \gidle{44}{45}{1.95}
  \draw[thin ink] (0,.9) -- ({\tu*50},.9);
  \draw[thin ink] (0,.9) -- (0,1.65);
  \node[lbls, anchor=south west] at (.08,1.0) {battery};
  \draw[ink, line width=1.5pt] (0,.9) -- ({\tu*19},.9) -- ({\tu*20},1.2)
        -- ({\tu*44},1.2) -- ({\tu*45},1.5) -- ({\tu*47},.9) -- ({\tu*50},.9);
  \node[redlbl, anchor=east, inner sep=1pt] at ({\tu*19.2},1.1) {$+1$};
  \node[redlbl, anchor=east, inner sep=1pt] at ({\tu*43.8},1.4) {$+1$};
  \node[redlbl, anchor=west, inner sep=1pt] at ({\tu*47.3},1.15) {$-2$};
\end{tikzpicture}
\caption{Counter-example if crossing tasks are forbidden ($m=2$, $D=20$, tasks $20,19,19,13,9$). Overflowing into the night (violet) discharges the battery, idle time (green) charges it. (i)~OPT with
$B=1$: the task of length $13$ overlaps two phases. (ii)~A MILP that forbids overlaps
either returns a 3-phase solution, or needs a battery of size $B=2$ to return
solution~(ii), which is infeasible under the hard constraint $B=1$.}
\label{fig:milp}
\end{figure}
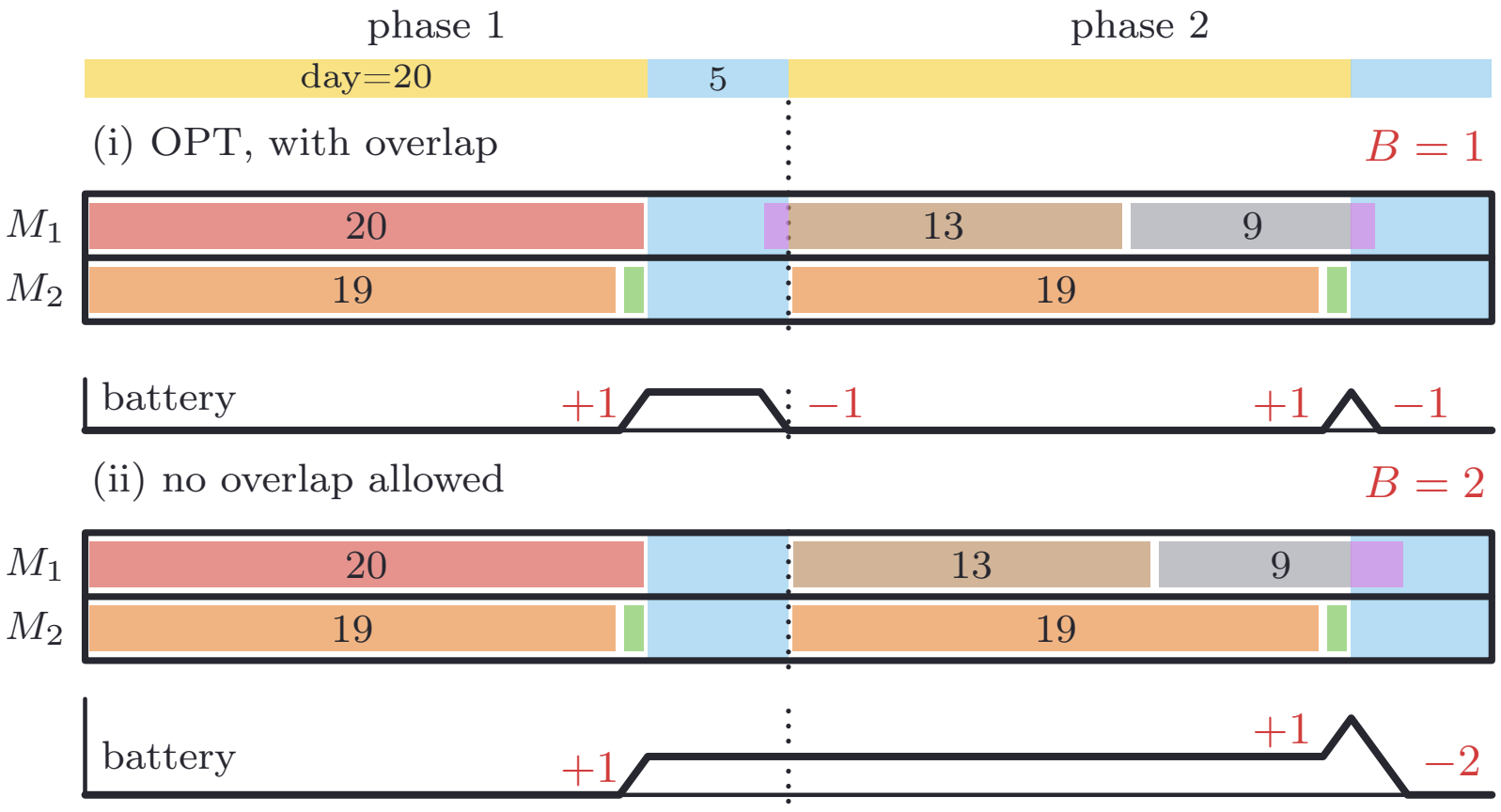

We propose two versions of the MILP. The first one, easy to understand (considering only constraints in black), forbids crossing tasks between two consecutive phases. This is a restriction of the problem, so its optimal value is at least $OPT_B$ and may be larger. The second one is more general  (considering black and \milpcolor{orange constraints}), it allows crossing tasks, which makes the MILP more complex, but it is necessary to reach the $OPT_B$, as shown by the example of Figure~\ref{fig:milp}.
If crossing tasks are forbidden, two phases are enough with a battery of
capacity $B=2$, but three phases are needed with $B=1$: in the second
phase, one machine has to run for two time units after the end of the
daylight period, and the battery cannot store enough energy. If crossing
tasks are allowed, two phases are enough even with $B=1$: this machine
starts its first task of the second phase one time unit before the end of
the first night. The energy needed from the battery is then split between
the two nights, one unit each, and never exceeds its capacity.

Let $x_{i,j,k}$ be a binary variable that equals 1 if task $j$ is executed on machine $i$ during phase $k$, and 0 otherwise.
Let $w_{i,j,k}$ be a binary variable that equals 1 if tasks $j$ starts on machine $i$ during the night of phase $k$ and completes during the daylight period of phase $k+1$, and let $q_{i,j,k}$ be the part of this task executed during the night of phase $k$; the remaining part of the task executed at the beginning of the next daylight period of phase $k+1$ is $p_jw_{i,j,k}-q_{i,j,k}$, before the other tasks on machine $i$. Each task is either executed within a phase or crosses one boundary (Constraint~\eqref{eq:cross-or-not-cross}).
For machine $i$, $Q_{i,k-1}$ denotes the part of the crossing task executed at the end of the night of phase $k-1$, and $R_{i,k}$ the part of this crossing task executed at the beginning of the daylight period of phase $k$ (Constraints~\eqref{eq:milp-cross-one}--\eqref{eq:milp-R}).
Since machine $i$ starts at the beginning of the daylight period, after the part $R_{i,k}$ of a crossing task, if any, either it completes its tasks of phase $k$ within the daylight period, or it keeps running during the night.
In the first case, machine $i$ is idle at the end of the daylight period, and its share of the production is sent to the battery during $s^+_{i,k}$ time units.
In the second case, machine $i$ runs on the battery during the first $s^-_{i,k}$ time units of the night period. The running time of machine $i$ in phase $k$ is thus at most $D_k-s^+_{i,k}+s^-_{i,k}$ (Constraint~\eqref{eq:milp-plusR}, which includes $R_{i,k}$). The binary variable $y_{i,k}$ equals 1 in the first case and 0 in the second case, so that $s^+_{i,k}$ and $s^-_{i,k}$ are not both positive (Constraints~\eqref{eq:splusy} and~\eqref{eq:smoinsy}).
Note that this holds for each machine separately: in the same phase, a machine sends its production to the battery during the daylight period while another one runs on the battery during the night period.
The crossing task starts after the first $s^-_{i,k}$ time units of the night, and completes at the end of the night (Constraint~\eqref{eq:milp-night}). Note that $y_{i,k}=1$ does not prevent $Q_{i,k}>0$: machine $i$ may be idle at the end of the daylight period and at the beginning of the night, and start its crossing task before the end of the night; this is precisely what saves energy in the battery. During the night, the battery level only decreases, so this order inside the night does not change the constraints on the battery.

The total times $t^c_k$ and $t^d_k$, summed over the machines (Constraints~\eqref{eq:tc} and~\eqref{eq:td}; $t^d_k$ includes the parts $Q_{i,k}$ of the crossing tasks), give the evolution of the battery level: $b_k$, the charge left in the battery at the end of phase $k$, equals $b_{k-1}$ plus $\eta_c t^c_k$ (charge) minus $t^d_k/\eta_d$ (discharge), and the battery never exceeds its capacity $B$ (Constraints~\eqref{eq:bk}--\eqref{eq:b0}, as in Section~\ref{sec:framework}).
Finally, the binary variable $z_k$ equals 1 if at least one task is executed during phase $k$ (Constraint~\eqref{eq:milp-defz}, and Constraint~\eqref{eq:milp-z} for a task that completes in phase $k+1$), so that $K$ is at least the index of the last phase used (Constraint~\eqref{eq:nbPeriods}).\\

\begin{align}
& \min K \nonumber\\
1 & = \sum_{k = 1}^{\bar K}\sum_{i\in\mathcal{M}} \big(x_{i,j,k}\milpcolor{\ +\ w_{i,j,k}}\big)               & j \in \mathcal{T} \label{eq:cross-or-not-cross}\\
\milpcolor{R_{i,k}}\ & +  \sum_{j\in\mathcal{T}} x_{i,j,k} \times p_j \leq D_k - s^+_{i,k} + s^-_{i,k}       & i \in \mathcal{M}, 1 \leq k \leq \bar{K} \label{eq:milp-plusR}\\ 
0 & \leq s^+_{i,k} \leq y_{i,k}D_k               & i \in \mathcal{M}, 1 \leq k \leq \bar{K} \label{eq:splusy}\\ 
0 & \leq s^-_{i,k} \leq N_k(1-y_{i,k})          & i \in \mathcal{M}, 1 \leq k \leq \bar{K} \label{eq:smoinsy}\\ 
t_{k}^c &= \sum_{i=1}^m s^+_{i,k}                & 1 \leq k \leq \bar{K} \label{eq:tc}\\ 
t_{k}^d &= \sum_{i=1}^m \big(s^-_{i,k} \milpcolor{\ +\  Q_{i,k}}\big)               & 1 \leq k \leq \bar{K}  \label{eq:td}\\
b_k & = b_{k-1} + \eta_c t_{k}^c - \frac{1}{\eta_d}t_{k}^d  & 1 \leq k \leq \bar{K} \label{eq:bk}\\
b_{k-1} & + \eta_c t_k^c \leq B                    & 1 \leq k \leq \bar{K}\\
0 & \leq b_{k}                                   & 1 \leq k \leq \bar{K}\\
b_0 & = 0 & \label{eq:b0}\\
x_{i,j,k} & \leq  z_k   & j \in \mathcal{T}, \ i \in \mathcal{M}, \ 1 \leq k \leq \bar{K} \label{eq:milp-defz} \\
\milpcolor{\sum_{j\in\mathcal{T}} w_{i,j,k} \ } & \milpcolor{\leq 1 } & \milpcolor{i\in\mathcal{M},\ 1\leq k<\bar{K}}\label{eq:milp-cross-one}\\
\milpcolor{0\ } & \milpcolor{\leq q_{i,j,k}\leq p_j\,w_{i,j,k}} &\milpcolor{ j\in\mathcal{T},\ i\in\mathcal{M},\ 1\leq k<\bar{K}}\\
\milpcolor{Q_{i,k}\ } &\milpcolor{ = \sum_{j\in\mathcal{T}} q_{i,j,k}} &\milpcolor{ i\in\mathcal{M},\ 1\leq k\leq\bar{K}}\\
\milpcolor{R_{i,k}\ } & \milpcolor{ = \sum_{j\in\mathcal{T}}\big(p_j\,w_{i,j,k-1}-q_{i,j,k-1}\big)} &\milpcolor{ i\in\mathcal{M},\ 2\leq k\leq\bar{K}}\label{eq:milp-R}\\
\milpcolor{s^-_{i,k} \ +\ Q_{i,k} \ } & \milpcolor{\leq N_k } &\milpcolor{ i\in\mathcal{M},\ 1\leq k\leq\bar{K}}\label{eq:milp-night}\\
\milpcolor{w_{i,j,k} \ } & \milpcolor{\leq\  z_{k+1}} &\milpcolor{ j\in\mathcal{T},\ i\in\mathcal{M},\ 1\leq k<\bar{K}}\label{eq:milp-z}\\
z_k \times k & \leq K  & 1 \leq k \leq \bar{K} \label{eq:nbPeriods}\\
\milpcolor{R_{i,1}} & \milpcolor{=0,\quad w_{i,j,\bar K}=0,\quad Q_{i,\bar K}=0} & \milpcolor{j\in\mathcal{T},\ i\in\mathcal{M}}\\
y_{i,k} & \in \{0, 1\}  & i \in \mathcal{M}, \ 1 \leq k \leq \bar{K}\\
x_{i,j,k} & \in \{0,1\}, \ \milpcolor{\ w_{i,j,k} \in \{0,1\},\quad q_{i,j,k}\geq 0} & j \in \mathcal{T}, \ i \in \mathcal{M}, \ 1 \leq k \leq \bar{K}\\
z_k & \in \{0,1\}       & 1 \leq k \leq \bar{K}
\end{align}

\section{Simplified settings}
\label{sec:simplified}
The model of Sections~\ref{sec:framework}--\ref{sec:milp} is general. The theoretical results of Sections~\ref{sec:approx-loss} and~\ref{sec:noloss} hold in a simplified setting, defined by the one hypothesis and one remark below.

\begin{hypothesis}\label{as:uniform}
All daylight periods have the same duration, $D_k=D$ ($1\leq k\leq\Bar{K}$).
\end{hypothesis}
\noindent This condition is strong: it makes the problem without battery a \textsc{Bin Packing} problem with bins of identical capacity $D$ (Proposition~\ref{prop:bp}), which our algorithms rely on. With daylight periods of different durations, the bins have given capacities $D_1,D_2,\dots$, in this order; to our knowledge, this variant differs from the variable-sized bin packing problem~\cite{friesen1986variable, murgolo1987efficient}, in which the size of each bin is chosen. Our approximation results do not hold, in their current form, for daylight periods of different durations.

\begin{remark}
\label{as:efficiency} 
We can consider that the charge and discharge efficiencies are equal: $\eta_c=\eta_d=\eta$. Indeed a battery with efficiencies $(\eta_c,\eta_d)$ and capacity $B$ admits exactly the same feasible schedules as a battery with efficiencies $(\eta,\eta)$ and capacity $B'$, where $\eta=\sqrt{\eta_c\eta_d}$ and $B'=B\sqrt{\eta_d/\eta_c}$.
\end{remark}
\begin{proof}
Let $\lambda=\sqrt{\eta_d/\eta_c}$, so that $\lambda\eta_c=\eta$ and $\lambda/\eta_d=1/\eta$. Multiplying the battery equations of Section~\ref{sec:framework} by $\lambda$ gives, with $b'_k=\lambda b_k$ and $\beta'_k=\lambda\beta_k$,
\[
\beta'_k=b'_{k-1}+\eta\,t^c_k\leq \lambda B=B',\qquad b'_k=\beta'_k-\frac{t^d_k}{\eta}\geq 0,\qquad b'_0=0 .
\]
These are the equations of a battery $(\eta,\eta,B')$, with the same $t^c_k$ and $t^d_k$, hence the same schedules.
In particular, a result stated for $(\eta,\eta,B=\mu D)$ holds for $(\eta_c,\eta_d,B)$ with $\eta=\sqrt{\eta_c\eta_d}$ and $\mu=\frac{B}{D}\sqrt{\eta_d/\eta_c}$.
\end{proof}

\begin{proposition}[Problem without battery]\label{prop:bp}
Assume that all daylight periods have duration $D$. Without battery, an instance $I$ is feasible if and only if $p_{\max}\leq D$, and then $OPT_0(I)=\lceil BP(I)/m\rceil$, where $BP(I)$ is the optimum of the \textsc{Bin Packing} instance with items $p_j$ and bins of capacity $D$. In particular, $OPT_0(I)=BP(I)$ for $m=1$.
\end{proposition}
\begin{proof}
Without battery, no energy is available at night, so a machine only runs tasks during daylight periods, and a task lies entirely within one daylight period of one machine. Hence the instance is feasible if and only if $p_{\max}\leq D$.
Each pair (machine, daylight period) is then a bin of capacity $D$, so a schedule with $K$ phases is a packing into at most $mK$ bins, and $K\geq\lceil BP(I)/m\rceil$.
Conversely, a packing into $q$ bins can be cut into $\lceil q/m\rceil$ groups of at most $m$ bins, each group being executed during one phase: the $m$ machines run simultaneously, which needs exactly the production $mP$. Hence $OPT_0(I)=\lceil BP(I)/m\rceil$.
\end{proof}

\begin{remark}
For $m=1$, computing $OPT_0$ is \textsc{Bin Packing}, which admits no $(\frac32-\varepsilon)$-approximation unless $\mathrm P=\mathrm{NP}$~\cite{GareyJ79}. For $m\geq 2$, deciding whether $OPT_0(I)=1$, i.e., whether the tasks fit into $m$ bins of capacity $D$, is NP-hard (by a reduction from \textsc{Partition} for $m=2$), so computing $OPT_0$ admits no $(2-\varepsilon)$-approximation unless $\mathrm P=\mathrm{NP}$.
\end{remark}

\newpage
\section{Complexity map and contributions summary}\label{sec:map}

Besides the exact MILP formulation Section~\ref{sec:milp}, Table~\ref{table:map} summarizes the remaining results of the paper. The notation is that of Section~\ref{sec:problem}. The results hold for uniform phases (Hypothesis~\ref{as:uniform}), and approximation ratios are measured against the optimum $OPT_0$ that cannot use the battery (the battery is seen as a resource augmentation).

\begin{table}[H]
\begin{center}
{\small\setlength{\tabcolsep}{3pt}\renewcommand{\arraystretch}{1.15}
\begin{tabular}{|p{1.7cm}|p{2.5cm}|p{7.5cm}|p{1.7cm}|}\hline
\textbf{Battery} & \textbf{Setting} & \textbf{Result} & \textbf{\#}\\\hline\hline
No battery\newline $B=0$ & any $m$ & \textsc{Bin Packing}: $OPT_0=\lceil BP/m\rceil$\newline 
				NP-hard, \newline
				same barriers $\frac{3}{2}$ ($m=1$) and $2$ (fixed $m\geq 2$) reached by algorithm \textsc{FFD-Phases}
			& Prop.~\ref{prop:bp}, \newline Sec.~\ref{sec:nobattery}\\ \hline
\multirow{2}{1.7cm}{With loss $\eta<1$, \newline any $B$} 
	& $m=1$ & 	NP-hard even if $OPT_B=2$.\newline
	 		No $(\frac{3}{2}-\varepsilon)$-approximation (against $OPT_B$ and $OPT_0$). \newline 
	 		\textsc{FFD-Phases}, which ignores the battery, is a $\frac{3}{2}$-approximation against $OPT_0$ (tight) 
	 	& Sec.~\ref{subsection:pertes-one-machine}, \ref{sec:loss-upper}\\\cline{2-4}
 	& fixed $m\geq 2$  & 	NP-hard even if $OPT_B=1$. \newline
 					No $(2-\varepsilon)$-approximation (against $OPT_B$ and $OPT_0$). \newline
 					\textsc{FFD-Phases} is a $2$-approximation against $OPT_0$ (tight). 
 				& Sec.~\ref{sec:approx-loss-batch}, \ref{sec:loss-upper}\\\hline
\multirow{2}{1.7cm}{Lossless $\eta=1$}
 & \emph{Large} battery 
 & any $m$: \ASAP is optimal and polynomial. 
    \begin{flushright} \begin{tcolorbox}[width=7cm, colback=gray!5,colframe=gray!40,boxrule=0.4pt,left=0.3em,right=0.3em,top=0.3em,bottom=0.3em]
        If $m\leq2$, \emph{Large} battery means: $B\!\geq p_{\max}$\\
        If $m\geq3$, \emph{Large} battery means: $B\!\geq \frac{(m+1)^2}{4m}p_{\max}$
    \end{tcolorbox}\end{flushright}
& Sec.~\ref{sec:asap}\\ \cline{2-4}
 & \emph{Small} battery & 	Complexity is still an open question.\newline
 					 	For $m=1$: Ratio against $OPT_0$, on every instance: $1+\varepsilon+\frac{1}{k+1}$ with $k$ guesses\newline
 					 	For $m\geq 2$: Ratio against $OPT_0$, on every instance: $1+\varepsilon+\frac{1}{T}$ for fixed $m$ with $k=mT-1$ guesses. 
 					 & Sec.~\ref{sec:approx}\\\hline
\end{tabular}}
\end{center} 
\caption{Complexity map for minimizing the number of phases. All the results hold in settings of Section~\ref{sec:simplified}.}
\label{table:map}
\end{table}

\newpage
\section{Problem with energy loss ($\eta_c$ or $\eta_d < 1$)}\label{sec:approx-loss}

Throughout this section we only need that $\eta_c$ or $\eta_d$ is strictly lower than one, so the battery is lossy. Without loss of generality, consider $\eta_c=\eta_d=\eta<1$ (Remark~\ref{as:efficiency}): one unit of energy sent through the battery gives back at most $\eta^2$ units of work. The algorithms are allowed to use the battery, and their output is compared to $OPT_0$ (the battery is a resource augmentation). The lower bounds below hold against both $OPT_0$ and $OPT_B$.\\

We show that, whatever its capacity $B \geq 0$, the battery does not help in the worst case: the problem is NP-hard even when the optimal is tiny (two phases with one machine and a single phase with $m\geq 2$ machines). This rules out any approximation ratio better than $\frac{3}{2}$ for $m=1$ and better than $2$ for every fixed $m\geq 2$, and both bounds are reached by running \textsc{FFD} while ignoring the battery.\\

All these results come from the same reduction from \textsc{Partition} and from the same ingredient, an energy balance: when energy is lost, a schedule that uses the battery on $K$ phases executes a total work strictly smaller than $mKD$. Hence, on an instance whose total work is exactly $mqD$ (it exactly fills $q$ phases), a schedule with at most $q$ phases does not use the battery, so it is a plain \textsc{Bin Packing} solution, and a schedule that uses the battery has at least $q+1$ phases. The only difference between $m=1$ and $m\geq 2$ is the number $q$ of phases that the two bins of the \textsc{Partition} construction represent: $q=2$ with one machine, $q=1$ with several machines.\\

Unlike in Section~\ref{sec:noloss} (where the case $\eta=1$ is studied according to $B$), the size of the battery plays no role here. 
We first state the three building blocks (Section~\ref{sec:loss-ingredients}), then treat one machine, then several machines, and we end with the matching upper bounds (Section~\ref{sec:loss-upper}). 

\subsection{Building blocks of the reductions}\label{sec:loss-ingredients}

\begin{recall} 
\textbf{Proposition~\ref{prop:bp}: Bins and Phases}. Without battery, a task cannot run at night, hence lies entirely within one daylight period of one machine. If all days have length $D$, the instance $I$ is feasible iff $\pmax\leq D$, and $OPT_0(I) = \lceil BP(I)/m\rceil$, where $BP(I)$ is the optimum of the Bin Packing instance whose items are the tasks (item $j$ has size $p_j$) and whose bins have capacity $D$. For $m=1$, $OPT_0(I)=BP(I)$. For one machine a phase is a bin. For $m$ machines a phase is a group of $m$ bins. \\

A schedule with $K$ phases that does not use the battery is exactly a packing of the tasks into at most $mK$ bins of capacity $D$ (the bins of a phase are its $m$ pairs (machine, daylight period)). Conversely, a packing into at most $mK$ bins is cut into $K$ groups of at most $m$ bins, each group being one phase.\\
This vocabulary is the only link used between \problem and \textsc{Bin Packing}.
\end{recall}

\noindent\textbf{Definition:} A schedule \emph{uses the battery} if some 
task is executed, even partly, at night. Indeed, during the day, the solar 
panels deliver a power $mP$, which is enough to run the $m$ machines simultaneously: 
the battery is never discharged during the day, and it is only charged with 
the energy that idle machines do not use. It is discharged only at night. 
Hence, a schedule that does not use the battery is exactly a schedule of the
instance without battery, and conversely.

\begin{lemma}[Energy balance] Let $\eta<1$, $b_0=0$, let $I$ be an instance of total work $\mathcal{P}$, and $S$ be a feasible schedule on $K$ phases that uses the battery. Then $\displaystyle \mathcal{P} < mKD$.\label{lem:energy}\end{lemma}
\begin{proof}
Recall the notation $\mathcal{P}=\sum_{j\in\mathcal{T}}p_j$.
Let $W>0$ be the work supplied by the battery, and $E$ the energy charged in the battery. 
Charging $E$ stores $\eta E$, and running $W$ takes $W/\eta$ out of it. 
Since the battery cannot give back more than it received, $W/\eta\leq\eta E$, that is $E\geq W/\eta^2$. 
The remaining work $\mathcal P-W$ is supplied directly by the solar panels, and the total energy production is $mKD$ expressed in time. 
Hence $\mathcal P-W+E\leq mKD$, that is $\mathcal P\leq mKD+W-E \leq mKD+W-W/\eta^2 = mKD+W\left(1-\frac{1}{\eta^2}\right)$. 
Since $\eta < 1$, and $W > 0$ (we supposed $S$ uses the battery), then $\mathcal{P}<mKD$.
\end{proof}

\begin{lemma}[Tight]\label{lem:tight}
Let $\eta<1$, $B\geq 0$ and $q\geq 1$ an integer, and let $I$ be an instance with $\mathcal P=mqD$.
Every feasible schedule $S$ of $I$ with $K\leq q$ phases satisfies the three following properties: $S$ does not use the battery, $K=q$, and $S$ is a packing of the tasks into $mq$ bins of capacity $D$.
\end{lemma}
\begin{proof}\ \\
Suppose that $S$ uses the battery. By Lemma~\ref{lem:energy}, $\mathcal P<mKD$. Since $K\leq q$, we get $\mathcal P<mKD\leq mqD=\mathcal P$, which is impossible. So $S$ does not use the battery. \\
Since $S$ does not use the battery, no task is executed at night, and by Proposition~\ref{prop:bp}, $S$ is a packing of the tasks into $mK$ bins of capacity $D$.\\
The total size of the tasks is at most the total capacity of the bins: $mqD=\mathcal P\leq mKD$, hence $q\leq K$. Together with $K\leq q$, this gives $K=q$, and $S$ is a packing into $mK=mq$ bins.
\end{proof}

\begin{remark} 
\label{rem:pertes-tight-q+1}Equivalently, on a tight instance (with total work of $mqD$), every feasible schedule that uses the battery has at least $q+1$ phases. This is the contrapositive of the first assertion of Lemma~\ref{lem:tight}.
\end{remark}

\begin{corollary}\label{cor:tight}
Let $\eta<1$, $B\geq 0$ and $q\geq 1$ an integer, and let $I$ be an instance with $\mathcal P=mqD$ (its work exactly fills $q$ phases).
Depending on $I$, exactly one of the two following cases holds:
\begin{itemize}
\item \textbf{Yes-case.} The tasks can be packed into $mq$ bins of capacity $D$. Then $OPT_0(I)=OPT_B(I)=q$.
\item \textbf{No-case.} The tasks cannot be packed into $mq$ bins of capacity $D$. Then $OPT_B(I)\geq q+1$, and so $OPT_0(I)\geq q+1$.
\end{itemize}
\end{corollary}
\begin{proof}
\medskip
\noindent\emph{Yes-case.} Assume that the tasks can be packed into $mq$ bins of capacity $D$.\\
By Proposition~\ref{prop:bp}, this packing is a schedule with $q$ phases that does not use the battery. Hence $OPT_0(I)\leq q$. 
Since $OPT_B(I)\leq OPT_0(I)$, we get $OPT_B(I)\leq q$.
Let $S$ be a schedule with $OPT_B(I)$ phases. It has at most $q$ phases, so Lemma~\ref{lem:tight} gives that it has exactly $q$ phases. Hence $OPT_B(I)=q$.
Finally $q=OPT_B(I)\leq OPT_0(I)\leq q$, so $OPT_0(I)=OPT_B(I)=q$.

\medskip
\noindent\emph{No-case.} Assume that the tasks cannot be packed into $mq$ bins of capacity $D$.\\
Suppose that a feasible schedule $S$ with at most $q$ phases exists. Lemma~\ref{lem:tight} says that $S$ is a packing of the tasks into $mq$ bins of capacity $D$, which contradicts the assumption. So no feasible schedule has at most $q$ phases. Hence every feasible schedule has at least $q+1$ phases, and in particular $OPT_B(I)\geq q+1$. Since $OPT_0(I)\geq OPT_B(I)$, we also get $OPT_0(I)\geq q+1$.\end{proof}

\subsection{One machine: hardness ratio 3/2}\label{subsection:pertes-one-machine}
More precisely, we prove that the problem remains NP-hard even when the optimal solution uses only two periods. The proof follows the usual construction, establishing a dichotomy between yes- and no-instances, and then invoking the fact that the number of periods is integer-valued to obtain the claimed inapproximability threshold: see Theorem~\ref{th:NPHardwithlosses}.\\

\noindent\textit{Proof overview:} We reduce from \textsc{Partition}, which is NP-Complete. The instance is built so that its total work exactly fills two phases of the single machine, $\mathcal P=2D$: it is a tight instance (Corollary~\ref{cor:tight} with $m=1$ and $q=2$). On such an instance, a feasible schedule with at most two phases does not use the battery (Lemma~\ref{lem:tight}), hence it is a packing of the tasks into two bins of capacity $D$. A schedule that uses the battery has at least three phases. Hence in the yes-case $OPT_0=OPT_B=2$, and in the no-case every feasible schedule, whether it uses the battery or not, has at least three phases, so $OPT_B\geq 3$ (Theorem~\ref{th:NPHardwithlosses}). Since the number of phases is an integer, the gap between $2$ and $3$ phases gives the inapproximability threshold $\frac32$ (Corollary~\ref{cor:32innaprox}).
\medskip

\begin{theorem}
Let $\eta<1$ and $B\geq 0$ (possibly infinite). It is NP-hard to distinguish the instances of \problem on one machine with $OPT_0=OPT_B=2$ from those with $OPT_B\geq 3$.\label{th:NPHardwithlosses}\end{theorem} 
\begin{proof}
Let $I=\{a_1,\dots,a_n\}$ be an instance of \textsc{Partition} with $\sum_ja_j=2A$. We may assume $0<a_j\leq A$ for all $j$ (otherwise $I$ is a no-instance and we answer immediately). We build in polynomial time the instance $f(I)$ of \problem with one machine, $D=A$, and one task $p_j=a_j$ for each integer $a_j$. The construction does not depend on $\eta$ nor on $B$. \\
\indent The instance $f(I)$ satisfies Hypotheses~\ref{as:maxtask}, \ref{as:night} and~\ref{as:uniform}, and $\mathcal P=2A=2D$: it is a tight instance with $m=1$ and $q=2$. Its tasks can be packed into $2$ bins of capacity $D=A$ if and only if the integers $a_j$ can be split into two sets of sum $A$, that is if and only if $I$ is a yes-instance. \\
\indent By Corollary~\ref{cor:tight}, if $I$ is a yes-instance then $OPT_0(f(I))=OPT_B(f(I))=2$, and if $I$ is a no-instance then $OPT_B(f(I))\geq 3$. A polynomial-time algorithm that distinguishes the two cases would therefore decide \textsc{Partition}.
\end{proof}

\begin{corollary}\label{cor:32innaprox}
Let $\eta<1$ and $B \geq 0$. For every $\varepsilon>0$, there is no polynomial-time $(\frac{3}{2}-\varepsilon)$-approximation algorithm for \problem on one machine, unless $\mathrm P=\mathrm{NP}$, even if the ratio is measured against $OPT_0$ (and therefore also against $OPT_B$).
\end{corollary}
\begin{proof}
Suppose that a polynomial-time algorithm returns, for every instance, a feasible schedule with at most $(\frac{3}{2}-\varepsilon)\cdot OPT_0$ phases. Apply it to the instance $f(I)$ built from an instance $I$ of \textsc{Partition} (Theorem~\ref{th:NPHardwithlosses}). If $I$ is a yes-instance, then $OPT_0(f(I))=2$, so the algorithm returns at most $(\frac32-\varepsilon)\cdot2<3$ phases, hence at most $2$ since the number of phases is an integer. If $I$ is a no-instance, every feasible schedule has at least $OPT_B(f(I))\geq3$ phases. Hence the number of phases returned decides \textsc{Partition} in polynomial time, which implies $\mathrm P=\mathrm{NP}$.\\
(This is the \emph{gap argument}: if the optimum is $x$ on the yes-instances and at least $x+1$ on the no-instances, no ratio better than $\frac{x+1}{x}$ is possible, because the number of phases is an integer. Here $x=2$.)
\end{proof}

\subsection{Several machines: hardness ratio 2}\label{sec:approx-loss-batch}

\noindent\textit{Proof overview:} 
We reduce from \textsc{Partition} with the same construction as for the one-machine case, completed by additional $m-2$ tasks of size $D$ so that the total work is $\mathcal P=mD$. 
It is a tight instance with $q=1$ (Corollary~\ref{cor:tight}). On such an instance, a feasible schedule with a single phase does not use the battery (Lemma~\ref{lem:tight}), hence it is a packing of the tasks into $m$ bins of capacity $D$: the $m-2$ large tasks fill $m-2$ bins and the other tasks form a partition. And every schedule that uses the battery has at least two phases (Remark~\ref{rem:pertes-tight-q+1}). Hence $OPT_0=OPT_B=1$ in the yes case and $OPT_B\geq2$ in the no case, and the gap between $1$ and $2$ phases gives the threshold $2$. \medskip

\begin{theorem}
Let $m\geq2$ be fixed, $\eta<1$ and $B\geq 0$ (possibly infinite). It is NP-hard to distinguish the instances of \problem on $m$ machines with $OPT_0=OPT_B=1$ from those with $OPT_B\geq2$.
\end{theorem}
\begin{proof}
Let $I=\{a_1,\dots,a_n\}$ be an instance of \textsc{Partition} with $\sum_ja_j=2A$ and $0<a_j\leq A$ for all $j$. We build in polynomial time the instance $f(I)$ of \problem with $m$ machines, $D=A$, the tasks $p_j=a_j$, and $m-2$ additional tasks of size $D$ (none if $m=2$). \\
\indent It satisfies Hypotheses~\ref{as:maxtask}, \ref{as:night} and~\ref{as:uniform}, and $\mathcal P=2A+(m-2)D=mD$: it is a tight instance with $q=1$. A task of size $D$ fills a bin alone, so the tasks of $f(I)$ can be packed into $m$ bins of capacity $D$ if and only if the integers $a_j$ can be packed into $2$ bins of capacity $A$, that is if and only if $I$ is a yes-instance. \\
\indent By Corollary~\ref{cor:tight} with $q=1$, if $I$ is a yes-instance then $OPT_0(f(I))=OPT_B(f(I))=1$, and if $I$ is a no-instance then $OPT_B(f(I))\geq2$. A polynomial-time algorithm that distinguishes the two cases would therefore decide \textsc{Partition}.
\end{proof}

\begin{corollary}
\label{cor:2innaprox}
Let $m\geq 2$, $\eta<1$ and $B \geq 0$. For every $\varepsilon>0$, there is no polynomial-time $(2-\varepsilon)$-approximation algorithm for \problem on $m$ machines, unless $\mathrm P=\mathrm{NP}$, even if the ratio is measured against $OPT_0$.
\end{corollary}
\begin{proof}
This is the gap argument of Corollary~\ref{cor:32innaprox} with $x=1$.
Suppose that such an algorithm exists and apply it to $f(I)$. If $I$ is a yes-instance, then $OPT_0(f(I))=1$, so it returns at most $(2-\varepsilon)\cdot 1<2$ phases, hence exactly $1$. If $I$ is a no-instance, it returns at least $OPT_B(f(I))\geq 2$ phases. This decides \textsc{Partition}.
\end{proof}

\newpage

\subsection{An algorithm matching the lower bound}\label{sec:loss-upper}

The lower bounds of the two previous subsections are tight (Corollary~\ref{cor:2innaprox}~and~\ref{cor:32innaprox}), and an algorithm that ignores the battery completely reaches them. We describe this algorithm, prove its guarantee against $OPT_0$ for one and for several machines, and conclude that, when it is lossy, the battery cannot improve the best worst-case ratio.

{
\algtext*{EndFor}
\algtext*{EndIf}
\begin{algorithm}[h]
\caption{\textsc{FFD-Phases} (Trivial adaptation of \textsc{First Fit Decreasing}~\cite{johnson_1973} to create bins)}
\label{alg:ffd-phases}
\begin{algorithmic}[1]
\Require An instance in the simplified setting (Section~\ref{sec:simplified}, with task sizes, daylight capacity $D$, and $m$ machines
\Ensure A feasible schedule without using the battery

\State Sort the tasks in non-increasing order of size
\State $F \gets 0$ ~~~~~~~~~~~ // initialize an empty list of bins $\mathcal{B}$
\ForAll{tasks $j$ in sorted order}
    \State Place $j$ in the first bin of $\mathcal{B}$ whose load remains at most $D$
    \If{no such bin exists}
        \State Open a new bin $B_{F+1}$ and append it to $\mathcal{B}$
        \State $F \gets F+1$
        \State Place $j$ in $B_F$
    \EndIf
\EndFor
\State $K \gets \lceil F/m \rceil$
\For{$k \gets 1$ \textbf{to} $K$}
    \For{$i \gets 1$ \textbf{to} $m$}
    	\If {$(k-1)m+i \leq F$ }~~~~~~~~~~~//(i.e., if $B_{(k-1)m+i}$ exists) 
        \State Schedule tasks of $B_{(k-1)m+i}$ sequentially on machine $i$ at phase $k$, 
    	\EndIf
    \EndFor
\EndFor
\State \Return the resulting schedule
\end{algorithmic}
\end{algorithm}
}

The battery is never used. Since every bin has load at most $D$, this is a feasible schedule (Proposition~\ref{prop:bp}) with $\lceil F/m\rceil$ phases. The algorithm runs in $O(n\log n)$ time and does not depend on $\eta$ nor on $B$.

\begin{theorem}[One machine] 
Let $\eta\leq 1$, $B\geq 0$ and $m=1$. \textsc{FFD-Phases} returns in polynomial time a feasible schedule with $K_{\mathrm{ffd}}\leq\frac{3}{2}\cdot OPT_0$ phases. \end{theorem}
\begin{proof}
Let $BP$ the optimal number of bins on the considered instance of \textsc{Bin Packing}, and $F$ the number of bins used by \textsc{FFD}.
For $m=1$, $K_{\mathrm{ffd}}=F$ and $OPT_0=BP$ (Proposition~\ref{prop:bp}), and $F\leq\frac{3}{2}BP$ by \textsc{FFD} absolute bound~\cite{Simchilevi94}. 
\end{proof}

\begin{theorem}[Several machines]
Let $\eta\leq1$, $B\geq0$ and $m\geq 2$. \textsc{FFD-Phases} returns in polynomial time a feasible schedule with $K_{\mathrm{ffd}}\leq 2 \cdot OPT_0$ phases. \end{theorem}
\begin{proof}
Let $BP$ be the optimal number of bins of the \textsc{Bin Packing} instance and $F$ the number of bins used by \textsc{FFD}. By Proposition~\ref{prop:bp}, $OPT_0=\lceil BP/m\rceil$.

\medskip
\noindent\emph{Step 1: from the optimum to a number of bins.}\\
Since $OPT_0=\lceil BP/m\rceil\geq BP/m$, we have $BP\leq m\,OPT_0$: the $OPT_0$ phases of an optimal schedule correspond to  $m\cdot OPT_0$ bins for \textsc{Bin Packing}. The bound of \textsc{FFD} used for one machine is a statement on bins, it does not depend on $m$: $F\leq\frac{3}{2}\cdot BP$. Hence $F\leq\frac{3}{2} m OPT_0.$

\medskip
\noindent\emph{Step 2: from bins back to phases.}\\
\textsc{FFD-Phases} groups the $F$ bins by $m$, so $K_{\mathrm{ffd}}=\lceil F/m\rceil \leq \lceil \frac{3}{2}\cdot OPT_0\rceil = OPT_0+\lceil OPT_0/2\rceil \leq 2\cdot OPT_0$
where the last equality and inequality holds because $OPT_0$ is an integer. \end{proof}

We now turn to the loss-free regime, which is the core positive result of the next section. Here, the battery can be exploited as a buffer that shifts energy from surplus periods to deficit periods without any loss. This additional flexibility allow us to recover a feasible schedule from a slightly overloaded approximation, and so to improve the classical approximation ratio obtained from \textsc{Bin Packing}.

\newpage
\section{Problem without energy loss} 
\label{sec:noloss}

Same as Section~\ref{sec:approx-loss}, this section refers to Section~\ref{sec:simplified}: every task satisfies $p_j\leq D$, all days and all nights last at least $\pmax$, and $\eta_c=\eta_d=\eta$. The battery is lossless (so $\eta=1$). The algorithms are allowed to use the battery, and their output is compared to $OPT_0$ (the battery is a resource augmentation).\\

When the battery is lossless, its capacity $B$ is the parameter that matters. We distinguish three regimes. With a very large battery, the greedy algorithm \ASAP is optimal on $m$ machines (Section~\ref{sec:asap}).

Without battery ($B=0$), the problem is exactly \textsc{Bin Packing}: no polynomial algorithm can have an \emph{absolute} approximation ratio better than $3/2$ for one machine, or better than $2$ for a fixed number of machines $m\geq 2$ (unless $\mathrm P=\mathrm{NP}$), and \textsc{FFD-Phases} reaches these ratios (Sections~\ref{sec:nobattery} and~\ref{sec:approx-loss}).

In between, the complexity of the problem remains open, but we propose approximation algorithms (Section~\ref{sec:approx}) whose ratio against $OPT_0$ is $1+\varepsilon+\frac1{k+1}$ 
when $m=1$ and $1+\varepsilon+\frac1{T}$ with $k = mT - 1$ otherwise 
for any constant number of machines and a number $k$ of guessing phases chosen by the user, hence arbitrarily close to $1$. This goes far below the two barriers above.

\subsection{A large battery: \ASAP algorithm is optimal}
\label{sec:asap}

Consider the tasks in an arbitrary order, indexed by $1,2,\ldots,n$.
The \ASAP algorithm partitions the tasks of this order into \emph{batches} as follows: let $j_k$ be the largest index such that $\sum_{j=1}^{j_k} p_j \leq kmD$; by convention $j_0=0$.
Then, the batch $k\geq1$ contains the tasks $j_{k-1}+1,j_{k-1}+2,\dots,j_k$.
We denote by $\ell=\left\lceil\frac{\mathcal{P}}{m\cdot D}\right\rceil$ the number of batches, where $\mathcal{P} = \sum_{j} p_j$.
The batch $k$ is mainly executed during phase $k$ by using as much as possible of the energy produced during daylight $k$.
However, if there is battery left after scheduling the batch $k-1$, then the batch $k$ starts its execution on night $k-1$.
To better explain the algorithm, we need some additional notation.
Let:
\begin{itemize}
\item $T_k=\sum_{j=j_{k-1}+1}^{j_k} p_j$ be the total processing time of batch $k$,
\item $\alpha_k$ be the energy left in the battery after scheduling all tasks of batches $1,2,\ldots,k$ (by convention, $\alpha_0=0$), and
\item $\beta_k$ be the total energy produced but not used at the end of daylight $k$ (recall that the solar energy is produced at a rate proportional to $m$ during daylight).
\end{itemize}
The algorithm uses the whole remaining energy $\alpha_{k-1}$ in order to start batch $k$ during the night $k-1$.
Specifically, a single machine is selected to start the execution of the $k$-th batch exactly $\alpha_{k-1}$ time units before the beginning of the daylight/phase $k$.
The tasks of a batch are scheduled using the classical \textit{List Scheduling} strategy according to which, whenever a machine becomes idle, an arbitrary not yet executed task is assigned and scheduled to it.

Note that, \ASAP supposes that the battery is large enough in order to not lose the solar energy produced during daylight.
In other words, the energy produced during each phase $k<\ell$ is either used to execute the tasks of batch $k$ or saved in the battery, and hence we can write
\begin{equation}\label{eq:asap}
\alpha_k = kmD - \sum_{j=1}^{j_k}p_j \quad \text{or equivalently} \quad \alpha_k - \alpha_{k-1} = mD - T_k.
\end{equation}
Lemma~\ref{lem:ASAP-batterysizeoptim} describes the size of the battery needed to make \ASAP an optimal algorithm, by giving an upper bound on the battery energy peaks.

\begin{algorithm}
\caption{As Soon As Possible (\ASAP)}
\begin{algorithmic}[1]
\State Consider the tasks in an arbitrary order $1,2,\ldots,n$.
\State Let $\mathcal{P} = \sum_{j} p_j$ and $\ell = \left\lceil\frac{\mathcal{P}}{m\cdot D}\right\rceil$.    By convention, define $\alpha_0=0$ and $j_0=0$.
\For {$k=1$ to $\ell$}
    \State Let $j_k$ be the largest index such that $\sum_{j=1}^{j_k} p_j \leq kmD$.
    \State Let batch $k$ be the set of tasks $\{j_{k-1}+1,j_{k-1}+2,\ldots,j_k\}$.
    \State \parbox[t]{0.95\linewidth}{Schedule the tasks of the batch $k$ using the classical List Scheduling strategy on the $m$ machines, by considering that one machine is available $\alpha_{k-1}$ time units before the beginning of the $k^{th}$ day, while the availability of any other machine starts in the beginning of the day.} 
    \State If $k<\ell$, then set $\displaystyle \alpha_k = \alpha_{k-1} + mD - T_k$
\EndFor
\end{algorithmic}
\end{algorithm}

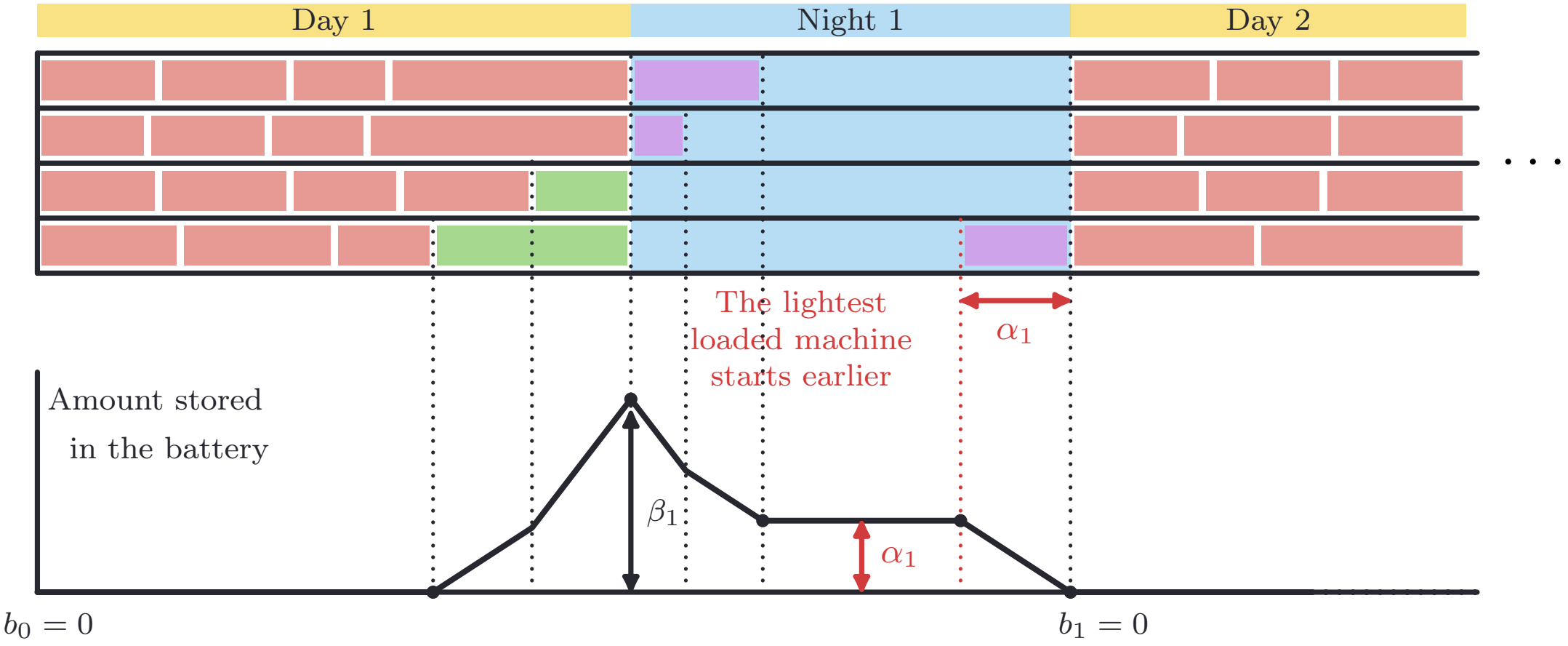
\begin{figure}[h]
\centering
\begin{tikzpicture}[x=1cm, y=1cm]
  \pgfmathsetseed{23} 
  \wash{(1.2,6.55) rectangle (6.6,6.85)}{daywash}
  \wash{(6.6,6.55) rectangle (10.6,6.85)}{nightwash}
  \wash{(10.6,6.55) rectangle (14.2,6.85)}{daywash}
  \wash{(6.6,4.4) rectangle (10.6,6.4)}{nightwash}
  \node[lbls] at (3.9  , 6.68) {Day 1};
  \node[lbls] at (8.6  , 6.68) {Night 1};
  \node[lbls] at (12.4 , 6.68) {Day 2};
  \foreach \zzi in {0,...,4}{\draw[ink] (1.2,{4.4+.5*\zzi}) -- (14.3,{4.4+.5*\zzi});}
  \draw[ink] (1.2,4.4) -- (1.2,6.4);
  \node at (14.85,5.4) {\Large $\cdots$};
  \begin{scope}
    \aqsetpale{.8}
    \taskspan{1.2}{4.4}{5.9}{.5}{1.1/tred,1.2/tred,.9/tred}
    \task{4.4}{5.9}{6.6}{6.4}{tred}
    \taskspan{1.2}{4.2}{5.4}{.5}{1/tred,1.1/tred,.9/tred}
    \task{4.2}{5.4}{6.6}{5.9}{tred}
    \taskspan{1.2}{4.5}{4.9}{.5}{1.1/tred,1.2/tred,1/tred}
    \task{4.5}{4.9}{5.7}{5.4}{tred}
    \taskspan{1.2}{3.9}{4.4}{.5}{1.3/tred,1.4/tred}
    \task{3.9}{4.4}{4.8}{4.9}{tred}
    \taskspan{10.6}{14.2}{5.9}{.5}{1.3/tred,1.1/tred,1.2/tred}
    \taskspan{10.6}{14.2}{5.4}{.5}{1/tred,1.4/tred,1.2/tred}
    \taskspan{10.6}{14.2}{4.9}{.5}{1.2/tred,1.1/tred,1.3/tred}
    \taskspan{10.6}{14.2}{4.4}{.5}{1.7/tred,1.9/tred}
  \end{scope}
  \task{6.6}{5.9}{7.8}{6.4}{dischargewash}
  \task{6.6}{5.4}{7.1}{5.9}{dischargewash}
  \task{5.7}{4.9}{6.6}{5.4}{chargewash}
  \task{4.8}{4.4}{6.6}{4.9}{chargewash}
  \task{9.6}{4.4}{10.6}{4.9}{dischargewash}
  \draw[dotline] (6.6,1.5) -- (6.6,6.4);
  \draw[dotline] (10.6,1.5) -- (10.6,6.4);
  \draw[dotline, draw=redmark] (9.6,1.5) -- (9.6,4.95);  
  \draw[reddarrow] (9.6,4.15) -- (10.6,4.15);
  \node[redlbl] at (10.1,3.85) {$\alpha_1$};
  \node[redlbl, anchor=north, text width=2.7cm, align=center, font=\footnotesize] at (8.15,4.28)
        {The lightest loaded machine starts earlier};
  \node[lbls, anchor=south west] at (1.25,3.12) {Amount stored};
  \node[lbls, anchor=south west] at (1.45,2.62) {in the battery};
  \draw[ink] (1.2,1.5) -- (14.3,1.5);
  \draw[ink] (1.2,1.5) -- (1.2,3.5);
  \draw[ink, line width=1.5pt] (1.2,1.5) -- (4.8,1.5) -- (5.7,2.085) -- (6.6,3.255)
        -- (7.1,2.605) -- (7.8,2.15) -- (9.6,2.15) -- (10.6,1.5) -- (12.8,1.5);
  \draw[ink, line width=1.5pt, dash pattern=on .01pt off 3.5pt] (12.8,1.5) -- (14.3,1.5);
  \draw[dotline] (4.8,1.5) -- (4.8,4.95);
  \draw[dotline] (7.8,1.5) -- (7.8,6.4);
  \draw[dotline] (7.1,1.5) -- (7.1,5.85);
  \draw[dotline] (5.7,1.5) -- (5.7,5.5);
  \foreach \zzpx/\zzpy in {4.8/1.5,6.6/3.255,7.8/2.15,9.6/2.15,10.6/1.5}{%
    \fill[fill=ink] (\zzpx,\zzpy) circle (.06);}
  \draw[reddarrow] (8.7,1.5) -- (8.7,2.15);
  \node[redlbl] at (9.05,1.82) {$\alpha_1$};
  \draw[inkdarrow] (6.6 , 1.5) -- (6.6, 3.15);
  \node[lbls] at (6.90, 2.22) {$\beta_1$};   
  \node[lbls] at (10.9  , 1.2) {$b_1=0$};
  \node[lbls] at (1.3  , 1.2) {$b_0=0$};

\end{tikzpicture}
\caption{Two consecutive phases of the algorithm and the battery level. Overflowing into the night (violet) discharges the battery, idle time (green) charges it.}
\label{fig:asap}
\end{figure}

\newpage

\begin{lemma}
For every phase $k<\ell$, it holds that $0\leq\alpha_k < p_{\max}$.
Moreover, $\alpha_{\ell} \geq 0$.
\label{lem:asap1}
\end{lemma}
\begin{proof}
By Equation~(\ref{eq:asap}) and the choice of $j_k$, we have that $\alpha_k \geq 0$ for every $k$, $1 \leq k \leq \ell$.

Assume now that $k <\ell$.
By the maximality of the choice of $j_k$, we have that
\[
    \sum_{j=1}^{j_k+1}p_j>kmD \Leftrightarrow
    p_{j_k+1} > kmD - \sum_{j=1}^{j_k}p_j = \alpha_k
\]
where the last equality comes again by Equation~(\ref{eq:asap}).
Therefore, $\alpha_k < p_{j_k+1} \leq p_{\max}$.
\end{proof}

In what follows, we say that a machine $i$ \textit{overflows} daylight during the phase $k$ if it completes the execution of its assigned tasks of batch $k$ after the end of the daylight of this phase.
Note that a machine which overflows during phase $k$ uses the battery to complete the execution of the batch $k$ during night.
Due to the List Scheduling strategy applied for scheduling a batch which does not leave unnecessary idles, a machine overflowing during a phase does never charge the battery during the same phase, and vice versa.

\begin{lemma}
For every phase $k$, $1 \leq k \leq \ell$, there is a non-overflowing machine, that is a machine which does not execute any task of batch $k$ during the night $k$.
\label{lem:asap2}
\end{lemma}
\begin{proof}
For contradiction, assume that all machines overflow during phase $k$.
Equivalently, all machines are fully occupied during the whole daylight $k$.
Hence, 
\[
    T_k > \alpha_{k-1}+mD = (\alpha_k - mD + T_k) +mD,
\]
where $\alpha_k$ is replaced according to Equation~(\ref{eq:asap}).
Therefore, we have that $\alpha_k<0$, which contradicts Lemma~\ref{lem:asap1}.
\end{proof}

\begin{lemma}
Every task of batch $k$ starts before the end of the daylight $k$ and ends before the end of the night $k$.
\label{lem:asap4}
\end{lemma}
\begin{proof}
For contradiction on the first part of the Lemma, assume that there is a task of batch $k$ that starts executing at a time $s$ during night $k$.
By the way that List Scheduling works, this means that all machines are occupied at time $s$, and hence all machines overflow on night $k$, which contradicts Lemma~\ref{lem:asap2}.

For the second part of the Lemma, observe first that all overflowing machines complete the execution of batch $k$ no later than $p_{\max}$ time units after the beginning of night $k$, since we just proved that all tasks start before the end of daylight.
By hypothesis~\ref{as:night}, the length of a night is at least the processing time of any task, and hence is bigger than $p_{\max}$, and the Lemma follows.
\end{proof}

\begin{lemma}
The battery is empty in the beginning of each phase $k \leq \ell$.
\label{lem:asap3}
\end{lemma}
\begin{proof}
By hypothesis~\ref{as:night}, the length of a night is bigger than the processing time of any task $p_{\max}$, while Lemma~\ref{lem:asap1} shows that $p_{\max} > \alpha_k$.
Since \ASAP uses an existing available machine (Lemma~\ref{lem:asap2}) for $\alpha_{k-1}$ time units to start batch $k$ during night $k-1$, the Lemma follows.
\end{proof}

The objective of the following Lemma is to determine how large should be the capacity of the battery in order to store the whole unused produced energy.
The proof of this Lemma proposes upper bounds on the peak amount of energy which is saved on the battery during any phase $k$ by \ASAP. 
The first one is based on the energy produced during daylight $k$, while the second is derived by the energy used during night $k$.
A combination of these two upper bounds with appropriate coefficients, leads to the capacity bound.

\begin{lemma}
A battery of capacity $B=\frac{(m+1)^2}{4m}\pmax$ is sufficient  
to complete all tasks of batch $k$ before the end of phase $k$, for every $k\leq \ell$.
\label{lem:ASAP-batterysizeoptim}
\end{lemma}

\begin{proof}
Fix a phase $k$ and let $m_o$ be the number of overflowing machines during this phase.
To simplify the notation, assume without loss of generality that the phase/daylight $k$ starts at time $0$.
Let $s_{j_k}$ be the starting time of $j_k$.
By Lemma~\ref{lem:asap4}, it holds that $s_{j_k} < D$.
Due to the way that List Scheduling works, all machines are occupied from the beginning of daylight $k$ at time $0$ up to time $s_{j_k}$, while the $m_o$ overflowing machines are fully occupied during daylight $k$.
By Lemma~\ref{lem:asap3}, the battery is empty at time $0$.
Hence, the overall unused produced solar energy $\beta_k$ at the end of daylight $k$ is completely produced during daylight $k$ and we have that
\begin{equation}\label{eq:unusedenergy}
    \beta_k \leq (m-m_o)(D-s_{j_k})
\end{equation}

Consider now a machine $i$ which overflows to the night $k$ and let $s$ be the starting time of the last task of the batch $k$ executed on $i$.
Since $j_k$ is the last task of the batch $k$ scheduled by the List Scheduling strategy, we have that $s \leq s_{j_k}$.
Hence, the machine $i$ completes the execution of the batch $k$ no later than time $s_{j_k}+p_{\max}$ which is bigger than $D$ since $i$ overflows.
Thus, the energy of the battery consumed by machine $i$ is at most $s_{j_k}+p_{\max}-D$, and the battery used by all $m_o$ overflowing machines of phase $k$ is at most $m_o(s_{j_k}+p_{\max}-D)$.
Therefore, for the energy $\delta_k$ needed to complete the tasks of the batch $k$ before the end of the phase/night $k$ we have that
\begin{equation}\label{eq:neededenergy}
    \delta_k \leq m_o(s_{j_k}+p_{\max}-D)
\end{equation}

We consider two cases.
\begin{description}
\item[$k<\ell$:] In this case, we want the whole energy which is produced but it is not used during daylight $k$ to be saved in the battery.
In other words, we need to prove that $\beta_k \leq B$ since $\beta_k$ corresponds to the energy peak of the battery.
Note that, if $k<\ell$, then $\beta_k=\delta_k+\alpha_k$, since by Lemma~\ref{lem:asap3} the battery is empty at the beginning of each phase and the energy of the battery is used to complete the batch $k$ and start the batch $k+1$ earlier, both during the night $k$.
Hence, by using Equation~(\ref{eq:neededenergy}), we have that $\beta_k \leq m_o(s_{j_k}+p_{\max}-D) + \alpha_k$.
By multiplying Equation~(\ref{eq:unusedenergy}) by $\frac{m_o}{m}$, the latter inequality by $1-\frac{m_o}{m}$, and adding them up, we get
\begin{align*}
\beta_k & \leq \frac{m_o}{m} (m-m_o)(D-s_{j_k}) + \left(1-\frac{m_o}{m}\right)\big(\alpha_k + m_o(s_{j_k}+p_{\max}-D)\big) \\
        & = \left(1-\frac{m_o}{m}\right) \big(m_o(D-s_{j_k}) + \alpha_k + m_o (s_{j_k}+p_{\max}-D)\big)\\
        & = \left(1-\frac{m_o}{m}\right) \big(\alpha_k + m_o p_{\max} \big) \\
        & \leq  \frac{(m-m_o)(1+m_o)}{m} p_{\max} & (\text{Lemma~\ref{lem:asap1}: } \alpha_k<p_{\max}) \\
        & \leq \frac{1}{m}\left(m-\frac{m-1}{2}\right)\left(1+\frac{m-1}{2}\right)   \pmax & \big(\text{maximum at } m_o=\frac{m-1}{2}\big) \\
        & = \frac{(m+1)^2}{4m} \pmax = B
\end{align*}
Note that if $m=2$, since $m_o$ is an integer, the bound of the previous inequality is maximal for $m_o\in\{0,1\}$, and equals $p_{max}$, hence $B=p_{max}$ is enough.

\item[$k=\ell$:] In this case, we don't necessarily need to save all unused solar energy in the battery, since it is the end of the schedule.
However, we need to guarantee that the energy in the battery at the end of the daylight $\ell$ is enough to complete the tasks of the batch $\ell$ during the night $\ell$, that is we need to prove that $\delta_{\ell} \leq \min\{\beta_{\ell},B\}$.

The energy needed to complete the tasks of batch $\ell$ during phase $\ell$ is equal to $T_{\ell}-\alpha_{\ell-1}$, since there is a part of the batch $\ell$ which is executed at the end of the night $\ell-1$.
These tasks are executed either during daylight $\ell$ using energy $mD-\beta_{\ell}$ or during night $\ell$ needing energy $\delta_{\ell}$.
Since there is no batch $\ell+1$,
we have that $mD - \beta_{\ell} + \delta_{\ell} = T_{\ell}-\alpha_{\ell-1}$.
Therefore
\begin{align*}
\delta_{\ell} & = T_{\ell}-\alpha_{\ell-1} - mD + \beta_{\ell} \\
              & = T_{\ell} - \left((\ell-1) mD - \sum_{j=1}^{j_{\ell-1}} p_{j}\right) - mD + \beta_{\ell} & (\text{Equation~(\ref{eq:asap})})\\
              & = \mathcal{P} - \ell mD + \beta_{\ell} \\
              & \leq \beta_{\ell} & (\text{Line~4 of \ASAP})
\end{align*}
By applying Equation~(\ref{eq:unusedenergy}), we get $\delta_{\ell} \leq (m-m_o)(D-s_{j_{\ell}})$.
By multiplying this last inequality by $\frac{m_o}{m}$, Equation~(\ref{eq:neededenergy}) by $1-\frac{m_o}{m}$, and adding them up, we get 
\begin{align*}
\delta_\ell &\leq \frac{m_o}{m} (m-m_o) (D-s_{j_{\ell}}) + \left(1-\frac{m_o}{m}\right) m_o(s_{j_{\ell}}+p_{\max}-D) \\
        & = \left(1-\frac{m_o}{m}\right) \big(m_o(D-s_{j_{\ell}}) + m_o(s_{j_{\ell}}+p_{\max}-D) \big)\\
        & = \left(1-\frac{m_o}{m}\right) m_o p_{\max} \\
        & \leq \frac{m}{4}p_{\max} & \big(\text{maximum at } m_o=\frac{m}{2}\big) \\
        & \leq B
\end{align*}
\end{description}
\bigskip

Figures~\ref{fig:asap1} and~\ref{fig:asap2} illustrate the cases $k<\ell$ and $k=\ell$, respectively.

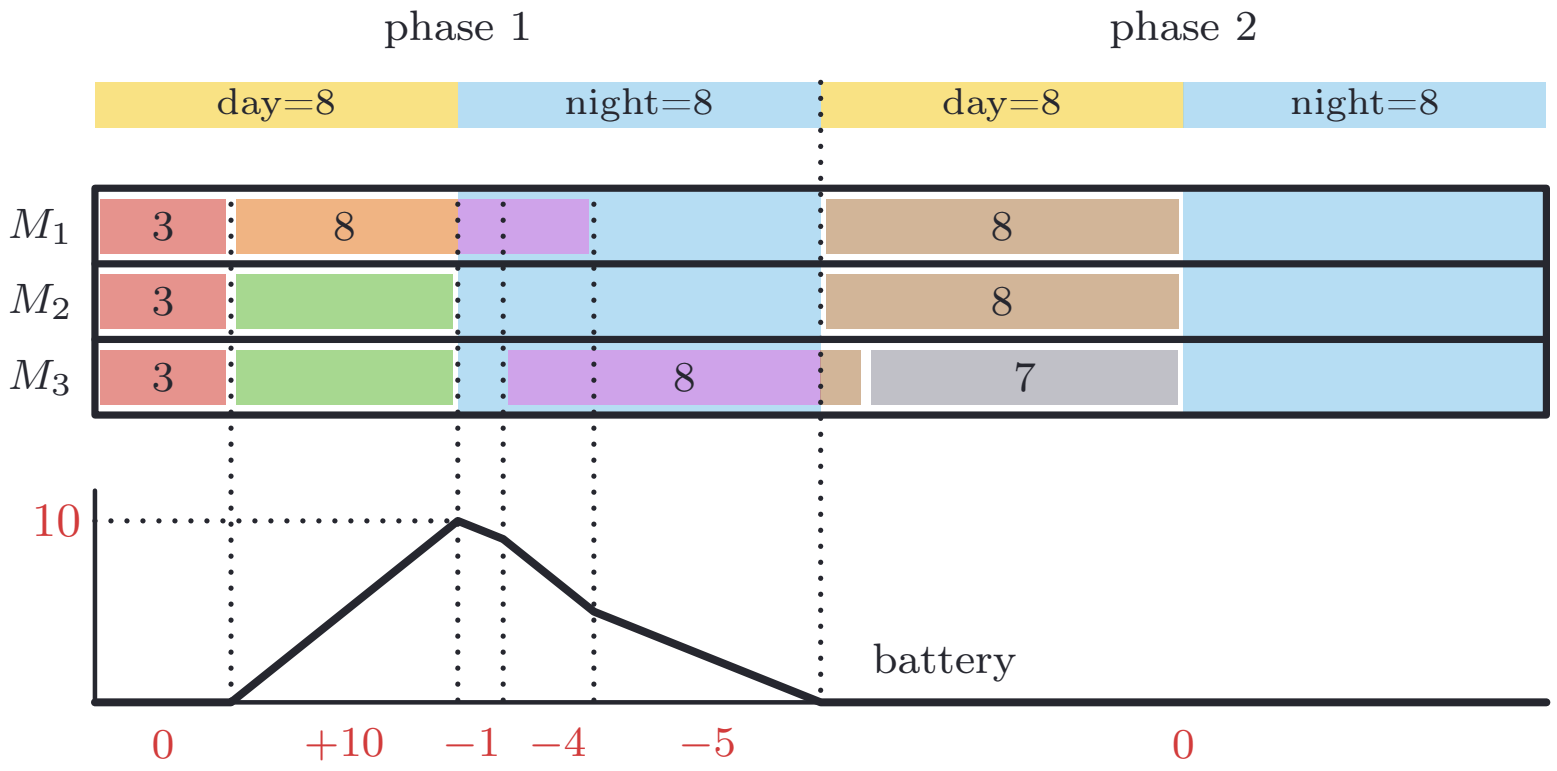
\begin{figure}[h]
\centering
\begin{tikzpicture}[x=1cm, y=1cm]
  \pgfmathsetseed{23}
  \renewcommand{\tu}{.3}
  \foreach \k/\n in {0/1,1/2}{
    \wash{({\tu*16*\k},5.8) rectangle ({\tu*(16*\k+8)},6.1)}{daywash}
    \wash{({\tu*(16*\k+8)},5.8) rectangle ({\tu*(16*\k+16)},6.1)}{nightwash}
    \wash{({\tu*(16*\k+8)},3.9) rectangle ({\tu*(16*\k+16)},5.4)}{nightwash}
    \node[lbls, font=\scriptsize] at ({\tu*(16*\k+4)},5.95) {day=8};
    \node[lbls, font=\scriptsize] at ({\tu*(16*\k+12)},5.95) {night=8};
    \node[lbls] at ({\tu*(16*\k+8)},6.45) {phase \n};
  }
  \draw[ink] (0,3.9) rectangle ({\tu*32},5.4);
  \foreach \y in {4.4,4.9}{\draw[ink] (0,\y) -- ({\tu*32},\y);}
  \foreach \i/\y in {1/4.9,2/4.4,3/3.9}{
    \node[lbls, anchor=east] at (-.1,{\y+.25}) {$M_\i$};}
  \foreach \y in {4.9,4.4,3.9}{\gtask{0}{3}{\y}{tred}{3}}
  \gtaskover{3}{8}{11}{4.9}{torange}{}\node[lbls] at ({\tu*5.5},5.15) {8};
  \foreach \y in {4.4,3.9}{\gidle{3}{8}{\y}}
  \gtaskpre{9}{16}{17}{3.9}{tbrown}{8}
  \gtask{16}{24}{4.9}{tbrown}{8}
  \gtask{16}{24}{4.4}{tbrown}{8}
  \gtask{17}{24}{3.9}{tgrey}{7}
  \foreach \t in {3,8,9,11}{\draw[dotline] ({\tu*\t},5.4) -- ({\tu*\t},2.0);}
  \draw[dotline] ({\tu*16},6.1) -- ({\tu*16},2.0);
  \draw[thin ink] (0,2.0) -- ({\tu*32},2.0);
  \draw[thin ink] (0,2.0) -- (0,3.4);
  \node[lbls, anchor=south west] at ({\tu*17},2.1) {battery};
  \draw[dotline] (0,3.2) -- ({\tu*8},3.2);
  \node[redlbl, anchor=east, inner sep=1pt] at (-.05,3.2) {$10$};
  \draw[ink, line width=1.5pt] (0,2.0) -- ({\tu*3},2.0) -- ({\tu*8},3.2)
        -- ({\tu*9},3.08) -- ({\tu*11},2.6) -- ({\tu*16},2.0) -- ({\tu*32},2.0);
  \foreach \c/\v in {1.5/0, 5.5/{+10}, 8.3/{-1}, 10.2/{-4}, 13.5/{-5}, 24/0}{
    \node[redlbl, font=\footnotesize, inner sep=1pt] at ({\tu*\c},1.72) {$\v$};}
\end{tikzpicture}
\caption{$m=3$, $D=N=8$, Batches$=(3,3,3,8)$ and $(8,8,8,7)$: everything fits in two phases. Overflowing into the night (violet) discharges the battery, idle time (green) charges it. Phase~1: $M_2$ and $M_3$ are idle for $5$ units each, so the battery reaches $10$. The task of length $8$ on $M_1$ overflows by $3$. Phase~2 starts $7$ units early on $M_3$ (violet, night~1) and spends the $7$ units left. Dotted lines mark the events that change the battery. The numbers below the curve are its variation between two dotted lines. The Battery reaches 10, when the upper bound from Lemma~\ref{lem:ASAP-batterysizeoptim} gives value $\frac{(m+1)^2}{4m}\pmax \approx 10.67$.}
\label{fig:asap1}
\end{figure}

\begin{figure}[h]
\centering
\begin{tikzpicture}[x=1cm, y=1cm]
  \pgfmathsetseed{23}
  \renewcommand{\tu}{.8}
  \wash{(0,5.8) rectangle ({\tu*6},6.1)}{daywash}
  \wash{({\tu*6},5.8) rectangle ({\tu*10},6.1)}{nightwash}
  \wash{({\tu*6},3.4) rectangle ({\tu*10},5.4)}{nightwash}
  \node[lbls, font=\scriptsize] at ({\tu*3},5.95) {day=6};
  \node[lbls, font=\scriptsize] at ({\tu*8},5.95) {night=4};
  \draw[ink] (0,3.4) rectangle ({\tu*10},5.4);
  \foreach \y in {3.9,4.4,4.9}{\draw[ink] (0,\y) -- ({\tu*10},\y);}
  \foreach \i/\y in {1/4.9,2/4.4,3/3.9,4/3.4}{
    \node[lbls, anchor=east] at (-.1,{\y+.25}) {$M_\i$};}
  \foreach \y in {4.9,4.4}{\gtask{0}{4}{\y}{tred}{4} \gtaskover{4}{6}{8}{\y}{torange}{}\node[lbls] at ({\tu*5},{\y+.25}) {4};}
  \foreach \y in {3.9,3.4}{\gtask{0}{4}{\y}{tred}{4} \gidle{4}{6}{\y}}
  \draw[thin ink] (0,1.4) -- ({\tu*10},1.4);
  \draw[thin ink] (0,1.4) -- (0,2.9);
  \node[lbls, anchor=south west] at (.08,1.95) {battery};
  \draw[dotline] (0,2.6) -- ({\tu*6},2.6);
  \node[redlbl, anchor=east, inner sep=1pt] at (-.05,2.6) {$4$};
  \draw[ink, line width=1.5pt] (0,1.4) -- ({\tu*4},1.4) -- ({\tu*6},2.6)
        -- ({\tu*8},1.4) -- ({\tu*10},1.4);
  \node[redlbl, anchor=east, inner sep=1pt] at ({\tu*4.7},2.1) {$+4$};
  \node[redlbl, anchor=west, inner sep=1pt] at ({\tu*7.1},2.3) {$-4$};
\end{tikzpicture}
\caption{The bound $\frac m4\pmax$ of the case $k=\ell$ is tight: $m=4$, $D=6$, six tasks of length $\pmax=4$. Two machines run a second task that overflows by $2$ into the night (violet) and discharges $4$. The two others are idle for $2$ units (green) and charge $4$. The battery reaches $4=\frac{m}{4}\pmax$.}
\label{fig:asap2}
\end{figure}
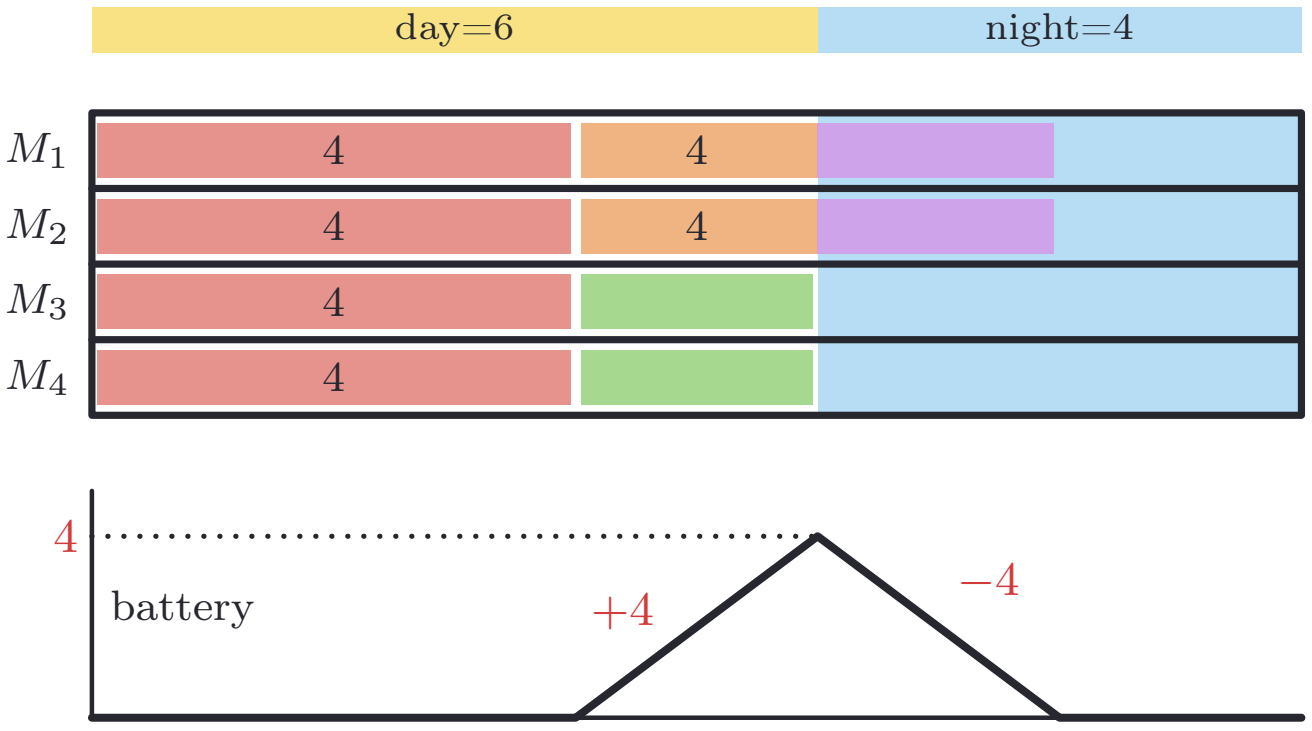
\end{proof}

\begin{theorem}
\ASAP is a polynomial-time optimal algorithm when $B\geq\frac{(m+1)^2}{4m}p_{\max}$.
\end{theorem}
\begin{proof}
Lemmas~\ref{lem:asap2}, \ref{lem:asap4}, \ref{lem:asap3} and~\ref{lem:ASAP-batterysizeoptim} imply the feasibility of \ASAP
by induction on $k$, no production is lost before phase $\ell$, and the production which may be lost in phase $\ell$ is not needed.
Moreover, \ASAP is optimal since by construction it uses a minimum number of phases $\ell=\left\lceil\frac{\mathcal{P}}{mD}\right\rceil$: whatever $B$, at most $mD$ units of energy are produced per phase, so every schedule has at least $\ell$ phases.
Finally, \ASAP running time is in $O(mn^2)$, since the for loop of Line~3 iterates $n$ times in the worst case, while List Scheduling can be implemented in $O(mn)$ time.
\end{proof}

\newpage
\subsection{No battery ($B=0$): \textsc{Bin Packing} problem}\label{sec:nobattery}

Without battery ($B=0$), a task cannot run at night and the problem is exactly \textsc{Bin Packing} (Proposition~\ref{prop:bp}): $OPT_0(I)=\lceil BP(I)/m\rceil$. It is NP-hard and, by Section~\ref{sec:approx-loss}, no polynomial algorithm has an approximation ratio (compared to $OPT_0$) better than $\frac{3}{2}$ for $m=1$, or better than $2$ for a fixed $m\geq 2$. Both ratios are reached by \textsc{FFD-Phases}~\ref{alg:ffd-phases}.

\subsection{A small battery: approximation results}\label{sec:approx-small}\label{sec:approx}\label{sec:small-noloss}

In this section, we study the loss-free regime ($\eta=1$), where the battery can genuinely improve the approximation guarantees obtained in the previous section. The key feature of this setting is that a bounded amount of stored energy can be shifted from surplus periods to deficit periods without any loss, which makes it possible to recover a feasible schedule from a slightly overloaded makespan approximation. \\

This is precisely the mechanism that breaks the classical barrier inherited from \textsc{Bin Packing}, which is $3/2$ for one machine and $2$ for several machines (Section~\ref{sec:approx-loss}). \\

The guiding idea is that, once the battery is available, one may first try to certify whether the optimum uses only a small number of periods, and then fall back on a classical \textsc{Bin Packing} heuristic when this is not the case. \\

This yields a two-level analysis. On one hand, when one of the guesses succeeds (in particular when $BP\leq k$), the algorithm finds a schedule with at most $OPT_0$ phases.\\

On the other hand, when all the guesses fail, $BP\geq k+1$ is certified (no assumption on the size of the optimum is needed), that is $OPT_0=\lceil\frac{BP}{m}\rceil\geq\lceil\frac{k+1}{m}\rceil$, which is $k+1$ for $m=1$. In this second case, a classical \textsc{Bin Packing} algorithm with a guarantee $\alpha\,BP+\beta$ uses at most $\big(\alpha+\frac{\beta}{k+1}\big)BP$ bins, and $k$ is ours to choose. For $m=1$ this is a ratio $\alpha+\frac{\beta}{k+1}$ against $OPT_0$. For $m$ machines, grouping the bins by $m$ costs less than one more phase: the schedule has at most $\big(\alpha+\frac{\beta}{k+1}\big)OPT_0+\frac{m-1}{m}$ phases, and choosing $k=mT-1$ (so that $OPT_0\geq T$) gives the ratio $\alpha+\frac{\beta+m-1}{mT}$, which is $\alpha+\frac{1}{T}$ for $\beta=1$.\\

With the approximation scheme of Fernandez de La Vega and Lueker~\cite{VegaL81}, $(\alpha,\beta)=(1+\varepsilon,1)$. For $m=1$ the ratio is $1+\varepsilon+\frac{1}{k+1}$ (Corollary~\ref{cor:vl-one}).  For $m$ machines and $k=mT-1$ it is $1+\varepsilon+\frac{1}{T}$ (Corollary~\ref{cor:vl-batch}). Both can be made arbitrarily close to $1$ by choosing $\varepsilon$ and $k$ (resp.\ $T$). Cheaper variants, with weaker ratios (for instance $\frac{13}{9}$ with \textsc{FFD} and two guesses for $m=1$), are given in the remarks at the end of Sections~\ref{sec:small-one} and~\ref{sec:batch}.\\

Throughout this subsection $\eta=1$, $b_0=0$ and $B=\mu D$ with $0<\mu<1$. For one machine the interesting range is $B<p_{\max}$, since \ASAP is optimal when $B\geq p_{\max}$ (from Section~\ref{sec:asap}).\\
We first state the ingredients shared by all the algorithms (Section~\ref{sec:small-ingredients}), then treat one machine (Section~\ref{sec:small-one}), then several machines (Section~\ref{sec:batch}). 

\subsubsection{Ingredients of the approximation algorithms}\label{sec:small-ingredients}

We use two classical tools. The first is the \textsc{Bin Packing} vocabulary of Proposition~\ref{prop:bp}: for one machine a phase is one bin, for $m$ machines a phase is a group of $m$ bins, and $OPT_0(I)=\lceil BP(I)/m\rceil$. The second is a Fully polynomial approximation scheme (FPTAS) for $Px\|C_{\max}$ with a constant number $x$ of machines~\cite{Sahni76}, applied to the $x$ bins of a guess. The ingredients below do not depend on the number of machines, except for the final grouping of the bins by $m$.\\

The makespan subproblem can be interpreted as a constrained \textsc{Bin Packing} surrogate: once the number of bins is fixed, the relevant question becomes whether the total processing load can be packed into bins of capacity $D$. In our setting, the bin size is not a free decision variable, since it is determined by the duration of a day. The makespan approximation is nevertheless useful because it provides a lower bound on the smallest feasible bin capacity for the guessed number of periods. Comparing this lower bound with $D$ allows us to rule out incorrect guesses: if the optimal makespan for the guessed number of periods already exceeds $D$, then the guess is too small. When the lower bound is at most $D$, the battery is used to absorb the cumulative overload created by the approximation, so that the resulting schedule remains feasible with respect to the original battery-constrained model.\\

\begin{definition}[Guess] 
\label{def:guess}
Let $x\geq 2$, let $\varepsilon_x=\min\{\frac{N}{D},\frac{\mu}{x-1}\}$, and let $S_x$ be the schedule returned by the FPTAS for $Px\|C_{\max}$ (on the tasks, with $x$ machines) with accuracy $\varepsilon_x$. Its $x$ bins have loads $\ell_1,\dots,\ell_x$, so that $\sum_i\ell_i=\mathcal P$. We say the guess $x$ \emph{succeeds} when we have both conditions \begin{enumerate}[label=(C\arabic*),leftmargin=*]
\item \label{c:sum} $\mathcal P\leq xD$ and 
\item \label{c:max} $\max_i\ell_i\leq(1+\varepsilon_x)D$.
\end{enumerate}
 Otherwise it \emph{fails}. The guess $1$ succeeds if $\mathcal P\leq D$, that is if all the tasks fit in one bin.
\end{definition}
The term $\frac{\mu}{x-1}$ keeps the total deficit below the capacity $B=\mu D$ of the battery, and the term $\frac{N}{D}$ keeps each deficit below $N$, which doesn't overflow in the next phase.

\begin{lemma}[Guess certificate]
\label{lem:guesscertificat} 
If $BP(I)\leq x$, then the guess $x$ succeeds. Hence, if the guess $x$ fails, then $BP(I)>x$.\label{lem:certificate}
\end{lemma}
\begin{proof}
If $BP(I)\leq x$, then the tasks fit in $x$ bins of capacity $D$, so $\mathcal P\leq xD$, which is \ref{c:sum}. If $BP(I)\leq x$, then the optimum of $Px\|C_{\max}$ is at most $D$. The FPTAS with accuracy $\varepsilon_x$ returns loads at most $(1+\varepsilon_x)D$, which is \ref{c:max}. For $x=1$, all the tasks fit in one bin, so $\mathcal P\leq D$.
\end{proof}

\begin{lemma}[Cost of a guess]
\label{lem:costcertificat} 
Assume that the guess 1 fails. Then, for every $x\geq 2$, $\frac{1}{\varepsilon_x}\leq \max\{n, \frac{x-1}{\mu}\}$. Hence for a constant $x$, the schedule $S_x$ is computed in time polynomial in $n$ and $\frac{1}{\mu}$. \label{lem:polynomailguess}
\end{lemma}
\begin{proof}
Since the guess 1 fails, $\mathcal{P}> D$. As $\mathcal{P}<np_{max}$, and since $p_{max}\leq N$, we get $\frac{N}{D}\geq \frac{p_{max}}{D}\geq \frac{1}{n}$. So $\varepsilon_x \geq \min\{\frac{1}{n},\frac{\mu}{x-1}\}$, which is the first claim. The FPTAS of Sahni runs in polynomial time in $n$ and $\frac{1}{\varepsilon}$ when the number $x$ of machines is constant, hence in $n$ and $\frac{1}{\mu}$.
\end{proof}

\bigskip 

The next Lemma shows that the battery absorbs the overload created by the approximation. The argument is an energy balance: a bin whose load is below $D$ leaves a part of the daylight unused, which charges the battery (surplus), while a bin whose load exceeds $D$ finishes its tasks during the night with the energy of the battery (deficit). Sorting the bins by non-decreasing load puts the surpluses before the deficits. \ref{c:sum} guarantees that the total surplus covers the total deficit. \ref{c:max} guarantees, through the accuracy $\varepsilon_x$, that the total deficit does not exceed the capacity $B=\mu D$ of the battery, and that each deficit fits in a night.

\begin{lemma}[Battery feasibility]\label{lem:approx-transformation}
Let $\eta=1$, $b_0=0$, $B=\mu D$ with
$0<\mu<1$, $m\geq 1$ and $x\geq 1$, and assume that the guess $x$ succeeds.
Let $q=\lceil x/m\rceil$, and let
$\ell_1\leq\dots\leq\ell_{qm}$ be the loads of the $x$ bins of $S_x$
completed by $qm-x$ empty bins, sorted by non-decreasing order.
Consider the schedule in which phase $f$ ($f=1,\dots,q$) executes the $m$ consecutive bins $\ell_{(f-1)m+1},\dots,\ell_{fm}$: each of the $m$ machines runs consecutively the tasks of one of these bins, from the beginning of daylight period $f$. This schedule is feasible for \problem and it has $q=\lceil x/m\rceil$ phases.
\end{lemma}

\begin{proof}

We show that the battery never goes below zero (it never exceeds $B$ by construction, since the production that cannot be stored is lost), and that the overflow of every bin fits in its night.\\

For each bin $i$, let $s_i=\max(0,D-\ell_i)$ be its \emph{surplus} and $e_i=\max(0,\ell_i-D)$ its \emph{deficit}, and let $S=\sum_i s_i$ and $E=\sum_i e_i$ (sums over the $qm$ bins).
If $E=0$, no bin overflows (this is the case for $x=1$, where the only bin has load $\mathcal P\leq D$ by definition of the guess $1$ ): every bin is executed during the daylight of its phase, the battery is not used, and there is nothing to prove. 

Assume now that $E>0$, then $x\geq 2$. Then we have those three inequalities: {\setlist[itemize]{itemsep=-0.2em}\vspace{-0.5em}\begin{enumerate}[label=(I\arabic*),leftmargin=4em]
\item \label{energy-cond-1} $E\leq S$. Indeed, $S-E=\sum_{i=1}^{qm}(D-\ell_i)=qmD-\mathcal P\geq xD-\mathcal P\geq 0$ by \ref{c:sum}, since $qm\geq x$.
\item \label{energy-cond-2} $E\leq B$. By \ref{c:max}, every bin $i$ of $S_x$ has a deficit $e_i\leq \varepsilon_xD\leq \frac{\mu}{x-1}D$. Moreover, at most $x-1$ bins have a load larger than $D$, since otherwise $\mathcal P>xD$,
against \ref{c:sum}. Hence $E\leq (x-1)\frac{\mu}{x-1}D=\mu D=B$.
\item \label{energy-cond-3} $e_i \leq N$ for every bin $i$ executed in phase $k$. Indeed
$e_i\leq \varepsilon_x D \leq N$ by Hypothesis~\ref{as:night}. The deficit of a bin
therefore fits in the night that follows its daylight period.
\end{enumerate}}

We go through the phases in order. In a phase, a machine whose bin has load $\ell_i<D$ (in particular a machine whose bin is empty) is idle during the last $s_i$ time units of daylight, and its production is stored in the battery (everything that exceeds the capacity $B$ is lost, which will not matter). A machine whose bin has load $\ell_i>D$ runs during the whole daylight on solar energy supply, then during the first $e_i$ time units of the night, with $e_i$ units of energy drawn from the battery. So in each phase the battery is first charged (during daylight), then discharged (at the beginning of the night).

Since $E>0$, there is a first phase that contains a bin with $\ell_i>D$. In the phases before it, nothing is drawn from the battery: it is only charged. Consider the moment when the daylight of this phase ends. At this moment: {\setlist[itemize]{itemsep=-0.2em}\vspace{-0.5em}\begin{itemize}
\item nothing has been drawn from the battery so far: the previous phases have no deficit bin, and the night of the current phase has not started,
\item all the surplus bins have already charged the battery: the bins are sorted by non-decreasing load, so a bin with $\ell_i<D$ cannot come after a bin with $\ell_i>D$, and therefore belongs to this phase or to an earlier one.
\end{itemize}}
Hence the charge of the battery is at least $E$. Indeed, if it has never been full, no energy has been lost and its charge is $S\geq E$ by inequality~\ref{energy-cond-1}; if it has been full at some moment, it is still full, since nothing has been drawn, and its charge is $B\geq E$ by inequality~\ref{energy-cond-2}.

From this moment on, the battery is never charged again (no surplus bin is left), and it is only discharged by the bins with $\ell_i>D$ of the current phase and of the following ones, for a total of exactly $E$. Its charge is therefore a non-increasing function of time which ends at a value at least $E-E=0$: it never goes below zero.

So the charge of the battery stays in $[0,B]$ at every time, and, by inequality~\ref{energy-cond-3}, the overflow of every bin fits in its night. All the tasks are therefore completed by the end of night $q$, which proves that the schedule is feasible with $q=\lceil x/m\rceil$ phases.
\end{proof}

\begin{corollary}[Dichotomy]
\label{lem:dichotomie}
Let $k\geq 1$ and run the guesses $1,2,\dots,k$. 
{\setlist[itemize]{itemsep=-0.2em}\vspace{-0.5em}\begin{itemize}
\item \emph{Success-case.} If some guess succeeds, let $x$ be the smallest successful guess. 
Then $ \lceil x/m\rceil\leq OPT_0(I)$\ and the schedule of Lemma~\ref{lem:approx-transformation} is feasible with $\lceil x/m\rceil$ phases.
\item \emph{Failure-case.} If all the guesses fail, Then $BP(I)\geq k+1$, hence $OPT_0(I)\geq\lceil\frac{k+1}{m}\rceil$.
 \end{itemize}}
\end{corollary}
\begin{proof} 
Failure-case: the guess $k$ failed, so $BP(I)>k$ from Lemma~(\ref{lem:certificate}).\\
Success-case: If $x=1$, then $BP(I)\geq 1 = x$. Otherwise, the guess $x-1$ failed so $BP(I)>x-1$, by same Lemma~\ref{lem:certificate}, that is $BP\geq x$ since  BP(I) is an integer. In both cases, $\lceil x/m\rceil\leq\lceil BP(I)/m\rceil=OPT_0(I)$ by Proposition~\ref{prop:bp}. The schedule is feasible by Lemma~\ref{lem:approx-transformation}
\end{proof}

\medskip

\begin{remark}
The success of a guess is not monotone in $x$. With $D=1$, $\mu=0.9$ and $8$ tasks of size $0.6$: the guesses $5$ and $8$ succeed while the guesses $4$, $6$ and $7$ fail. What is monotone is the certificate: every guess $x\geq BP(I)$ succeeds, and the failure of a guess $x$ certifies that $BP(I)>x$.
\end{remark}

\medskip

\begin{remark}[La Vega and Lueker \textsc{Aptas}]
\label{remark:vl}
For every $0<\varepsilon\leq1$ there is an Asymptotic Polynomial-Time Approximation Scheme $A_\varepsilon$ for \textsc{Bin Packing} such that $A_\varepsilon(I)\leq(1+\varepsilon)BP(I)+g(\varepsilon)$~\cite{VegaL81}. The analysis of Vazirani, in Theorem 9.3 of Approximation~Algorithm~\cite{AAVazirani}, shows that the additive term $g(\varepsilon)$ can be taken equal to $1$.
So, if $BP(I)\geq y$ for some $y\geq 1$, then $A_\varepsilon(I)\leq\big(1+\varepsilon+\frac1y\big)BP(I)$, since $1\leq\frac1y BP(I)$.
\end{remark}

\subsubsection{One machine problem}\label{sec:small-one}

\noindent\textit{Proof overview:} The algorithm runs the guesses $1,\dots,k$ one after the other (Algorithm~\ref{alg:gffd}). By corollary~\ref{lem:dichotomie}, either a guess succeeds and the schedule it returns is feasible with at most $OPT_0$ phases, or all the guesses fail, so that $OPT_0\geq k+1$ and the additive term (+1) of the APTAS is absorbed in a multiplicative loss of $(\frac{1}{k+1})$ (see~remark~\ref{remark:vl}). Letting $k$ grow make approximation ratio tend to $1+\varepsilon$. \\

The algorithm is based on a standard guess-and-verify paradigm. We guess the number $x$ of bins, and either we build a schedule on $x$ phases, or we prove that the optimum is larger than $x$. We first try to certify whether the optimum lies in a small range. If all such guesses fail, we fall back in a classical bin packing heuristic. This is the dual approximation technique of Hochbaum and Shmoys~\cite{HochbaumS87}: a guess is either refuted by a certificate, or answered by a schedule that slightly exceeds the bin capacity, here repaired by the battery.

\begin{algorithm}[H]
\caption{Guess-OPT-then-APTAS (\algoapproxname)}\label{alg:gffd}
\begin{algorithmic}[1]
\State \textbf{Guess 1:} if $\mathcal P\leq D$, return any list schedule.
\For{$x=2$ to $k$}
    \State $S_x \leftarrow{}$ schedule obtained by the FPTAS of Sahni~\cite{Sahni76} for $Px\|C_{\max}$, with $\varepsilon_x=\min\{\frac{N}{D},\frac{\mu}{x-1})$.
    \If{the guess $x$ succeeds (see the definition of the guesses: Def~\ref{def:guess}, Lemma~\ref{lem:guesscertificat})}
        \State Return the schedule of Lemma~\ref{lem:approx-transformation} (the bins of $S_x$ in non-decreasing order of loads)
    \EndIf
\EndFor
\State \textbf{Fallback:} ignore the battery and run $A_\varepsilon$ (from remark~\ref{remark:vl}) on the original instance.
\end{algorithmic}
\end{algorithm}

 Since $x\leq k$ is a constant, the FPTAS of Sahni can be used for $Px\|C_{\max}$, and each call is polynomial by Lemma~\ref{lem:polynomailguess}.
 
\begin{remark}
The number of guessing phases is a fixed constant $k$, chosen independently of the instance size. This is essential: the running time of the FPTAS is exponential in the number $x$ of machines, and $P||C_{max}$ is strongly NP-Hard when the number of machines is a part of the input~\cite{GareyJ79}, so no scheme polynomial in $x$ and in $\frac{1}{\varepsilon}$ can exist unless $P=NP$.
\end{remark}

Combining the guessing phase with the fallback heuristic yields a two-level approximation scheme. When one of the guesses $1,\dots,k$ succeeds (in particular when $BP(I)\leq k$, by the certificate Lemma~\ref{lem:guesscertificat}), the algorithm returns a schedule with at most $OPT_0(I)$ phases, where $OPT_0(I)$ is the optimum \emph{without} battery. Computing such a schedule is NP-hard without battery (already deciding whether $OPT_0(I)\leq 2$ is NP-hard, Section~\ref{sec:nobattery}). Here the resource augmentation given by the battery, even a small one, allows the algorithm to match, and possibly beat, this optimum. When all the guesses fail, $BP(I)\geq k+1$ and the ratio is inherited from the approximation scheme of Fernandez de la Vega and Lueker~\cite{VegaL81} (Remark~\ref{remark:vl}), whose guarantee has the form $(1+\varepsilon)BP+1$ (a multiplicative factor plus an additive constant): since $BP(I)$ is large, the additive constant is absorbed in the factor, which gives the ratio $1+\varepsilon+\frac1{k+1}$. For $m=1$ this ratio is below the barrier $\frac{3}{2}$ that \textsc{Bin Packing} imposes on every polynomial algorithm without battery (Section~\ref{sec:nobattery}) as soon as $\varepsilon+\frac1{k+1}<\frac{1}{2}$.

\begin{corollary}
\label{cor:vl-one}
Let $\eta=1$, $m=1$, $B=\mu D$ with $0<\mu<1$, $0<\varepsilon\leq1$ and $k\geq1$. \textsc{G-APTAS} with $k$ guesses (and $A_\varepsilon$ as fallback) returns, on every instance $I$, a feasible schedule with at most $\big(1+\varepsilon+\frac{1}{k+1}\big)OPT_0(I)$ phases, where $OPT_0(I)=BP(I)$. For fixed $\varepsilon$, $k$ and $\mu$ it runs in polynomial time.
\end{corollary}
\begin{proof}
Apply the dichotomy corollary~\ref{lem:dichotomie} with $m=1$. \\
\emph{Success-case:} a guess succeeds, so the algorithm returns a feasible schedule with at most $OPT_0(I)$ phases (battery feasibility Lemma~\ref{lem:approx-transformation}).\\
\emph{Failure-case:} all the guesses fail, so $OPT_0(I)=BP(I)\geq k+1$ and the algorithm falls back on $A_\varepsilon$, ignoring the battery. By Remark~\ref{remark:vl} with $y=k+1$, we have $A_\varepsilon(I)\leq\big(1+\varepsilon+\frac{1}{k+1}\big)BP(I)=\big(1+\varepsilon+\frac{1}{k+1}\big)OPT_0(I)$. \\
(Note that the constant hidden in the running time of $A_\varepsilon$ depends on $\varepsilon$ only, and is huge.)
\end{proof}

\medskip

\begin{remark}[Fewer guesses]
\label{rem:fewerguesses}
Some simple ideas reduce the number or cost of guesses without changing the guarantee of Corollary~\ref{cor:vl-one}. 
 {\setlist[itemize]{itemsep=-0.2em}\vspace{-0.5em} \begin{itemize}
\item Starting point. Since \textsc{FFD} is a $\frac{3}{2}$-approximation for \textsc{Bin Packing}, the guesses $x<\lceil\frac{2}{3}\textsc{FFD}(I)\rceil$ are useless and we start at $x_0=\lceil\frac{2}{3}\textsc{FFD}(I)\rceil$. If $x_0>k$, then $BP(I)\geq k+1$ and we directly apply the Fallback strategy.
\item Binary search. The success of a guess is not monotone in $x$, but every guess $x\geq BP(I)$ succeeds (Lemma~\ref{lem:guesscertificat}). We first test the guess $k$. If it fails, then $BP(I)>k$ and we apply the Fallback strategy. Otherwise we run a binary search on $[x_0,k]$, to find a value of $h \in [x_0,k]$ such that $(h-1)$ \emph{fails} and $h$ \emph{succeeds}. And we return the schedule of the guess $h$. The returned guess is not necessarily the smallest successful one, which is not needed. This reduces the number of calls to the PTAS from $k$ to $O(\log k)$. Since $k$ is a constant, it is a practical improvement and not a complexity one.
\item Cheaper schemes for $P_x||C_{max}$. The FPTAS of Sahni is exponential in the number $x$ of machines, and an EPTAS~\cite{JansenKV20}, whose running time has the form $f\left(\frac{1}{\varepsilon_x}\right)+poly(n)$ with $f$ exponential, may be cheaper. But the accuracy required is $\varepsilon_x=\min\{\frac{N}{D},\frac{\mu}{x-1}\}$, and we only know that $\frac{N}{D}\geq \frac{1}{n}$ (from Lemma~\ref{lem:polynomailguess}). Then $\frac{1}{\varepsilon_x}$ can be in order of $n$, and the EPTAS is no longer polynomial, even for a constant number of guesses. This is repaired by modifying $S_x$ into a schedule $S'_x$: as long as a bin has a load larger than $D+p_{max}$, move one of its tasks to a bin whose load is smaller than $D$. Such a bin exists by \ref{c:sum}, each task is moved at most once, and the total deficit does not increase. At the end, every deficit is at most $p_{max}\leq N_k$, so the overflow of every bin fits in night, and the total deficit is still at most B. The accuracy can then be $\varepsilon_x=\frac{\mu}{x-1}$ only, which is a constant, and any PTAS or EPTAS can be used, with the bins of $S'_x$ in place of those of $S_x$ in Lemma~\ref{lem:approx-transformation}.
\item The blackbox subroutine for $Px\|C_{\max}$: if the FPTAS for $Px\|C_{\max}$ is too costly, it can be replaced by an $\alpha$-approximation algorithm, as long as the overload it creates can be absorbed by the battery and fits in the nights, that is $\alpha-1\leq\varepsilon_x=\min\{\frac{N}{D},\frac{\mu}{x-1}\}$ for the guess $x$ (or only $\alpha-1\leq\frac{\mu}{x-1}$ with the modification $S'_x$ above): the two conditions of the definition of a successful guess are all that the certificate Lemma~\ref{lem:guesscertificat} and the battery feasibility Lemma~\ref{lem:ASAP-batterysizeoptim} use. The number $k$ of guesses is then no longer ours to choose: it is constrained by $\alpha-1\leq\frac{\mu}{k-1}$ (that is $k\leq1+\frac{\mu}{\alpha-1}$ when $\alpha$ does not depend on $x$), which depends strongly on the size of the battery, and the ratio of Corollary~\ref{cor:vl-one} can no longer be pushed arbitrarily close to $1$. For instance, \textsc{LPT}~\cite{Graham69} satisfies the condition for $k=2$ as soon as $\mu\geq\frac{1}{6}$ (and $N\geq\frac{D}{6}$ without the modification $S'_x$).\end{itemize}}
\end{remark}

\begin{remark}
One idea to reduce computational time of \algoapproxname, but that changes the guarantee proved in Corollary~\ref{cor:vl-one}, is replace the scheme $A_\varepsilon$ by \textsc{FFD}, which is much cheaper ($O(n\log n)$ time).
In~\cite{Dosa07}, Dósa proves the following additive bound for every instance: $\textsc{FFD}(I)\leq\frac{11}{9}BP(I)+\frac{6}{9}$.\\
So, if $BP(I)\geq y$ for some $y\geq 1$, then $\textsc{FFD}(I)\leq\big(\frac{11}{9}+\frac{6}{9y}\big)BP(I)$, since $\frac{6}{9}\leq\frac{6}{9y}BP(I)$. The proof of Corollary~\ref{cor:vl-one} is unchanged, with Dósa's bound and $y=k+1$ instead of Remark~\ref{remark:vl}: the ratio is $\frac{11}{9}+\frac{6}{9(k+1)}$. For $k=2$ it is $\frac{13}{9}$, which already goes below the barrier $\frac{3}{2}$ of \textsc{Bin Packing}, and needs only the guesses $1$ and $2$. If more guesses are possible (see the previous remark), the ratio tends to $\frac{11}{9}$, which is the limit of this fallback whatever $k$.
\end{remark}

\subsubsection{Problem with several machines}\label{sec:batch}

We now extend the algorithm \algoapproxname to $m$ machines. Almost everything has been done in Section~\ref{sec:small-ingredients}, where the battery feasibility Lemma and the dichotomy corollary are stated for any number of machines $m$. The bins of a guess are grouped by $m$ in phases, and a successful guess uses at most $OPT_0(I)=\lceil BP(I)/m\rceil$ phases. The only new ingredient is a rounding effect in the failure-case: the bins of the fallback are grouped by $m$, which costs less than one extra phase.

Let $m\geq 1$ be the number of machines. The algorithm \textsc{G-APTASM} runs the guesses $1,\dots,k$ of Algorithm~\ref{alg:gffd}, with the same FPTAS and the same accuracy $\varepsilon_x=\min\{\frac{N}{D},\frac{\mu}{x-1}\}$ (the FPTAS is applied to $x$ bins, whatever $m$).\begin{itemize}
\item If the guess $x$ succeeds, it returns the schedule of the battery feasibility Lemma
(Lemma~\ref{lem:approx-transformation}): the $x$ bins of $S_x$, 
completed by empty bins and sorted by non-decreasing loads, are grouped by $m$,
which gives $\lceil x/m\rceil$ phases. 
\item If all the guesses fail, it ignores the battery: it runs $A_\varepsilon$ (Remark~\ref{remark:vl}) on the original instance and groups by $m$, in any order, the $F=A_\varepsilon(I)$ bins obtained, which gives $\lceil F/m\rceil$ phases. This schedule is feasible without battery, since every bin has load at most $D$. For $m=1$ it is exactly Algorithm~\ref{alg:gffd}.
\end{itemize}

We compare $\textsc{G-APTASM}(I)$, which is the number of phases of the schedule returned, to $OPT_0(I)=\lceil BP(I)/m\rceil$ (Proposition~\ref{prop:bp}).

\emph{Proof overview: } the two cases are those of the dichotomy corollary~\ref{lem:dichotomie}. If a guess succeeds, the schedule is feasible and has at most $OPT_0(I)$ phases. If all the guesses fail, $BP(I)\geq k+1$, so the fallback has $F\leq r\,BP(I)$ bins, and grouping them by $m$ needs $\lceil F/m\rceil$ phases, that is $\frac Fm\leq r\,OPT_0(I)$ plus a rounding of at most $\frac{m-1}{m}$ phase. The corollary below turns this additive term into a multiplicative one by choosing $k=mT-1$, which guarantees $OPT_0(I)\geq T$.

\begin{theorem}
\label{th:batch}
Let $\eta=1$, $B=\mu D$ with $0<\mu<1$, $m\geq1$, $0<\varepsilon\leq1$ and $k\geq 1$, and set $r=1+\varepsilon+\frac1{k+1}$. For fixed $\mu$, $\varepsilon$ and $k$, \textsc{G-APTASM} runs in polynomial time and returns a feasible schedule such that:\begin{itemize}
\item if one guess succeeds, $\textsc{G-APTASM}(I)\leq OPT_0(I)$
\item if no guess succeeds, $\textsc{G-APTASM}(I)\leq r\cdot OPT_0(I)+\frac{m-1}{m}$.
\end{itemize}
\end{theorem} 
\begin{proof}
Apply the dichotomy corollary~\ref{lem:dichotomie}. \\
\noindent \emph{Success-case.} Let $x$ be the smallest successful guess. The schedule returned is feasible by Lemma~\ref{lem:approx-transformation}, and it has $\lceil x/m\rceil\leq OPT_0(I)$ phases by the dichotomy corollary. \\ \noindent\emph{Failure-case.} All the guesses fail, so $BP(I)\geq k+1$, and the schedule is the grouping by $m$ of the $F=A_\varepsilon(I)$ bins of the fallback, feasible without battery. By Remark~\ref{remark:vl} with $y=k+1$, $F\leq rBP(I)$. Since $F$ is an integer, $\lceil\frac Fm\rceil\leq\frac{F+m-1}{m}$, hence $\textsc{G-APTASM}(I)\leq\frac{r\,BP(I)}{m}+\frac{m-1}{m}\leq r\big\lceil\frac{BP(I)}{m}\big\rceil+\frac{m-1}{m}=r\cdot OPT_0(I)+\frac{m-1}{m}$. 
Finally the algorithm makes at most $k-1$ calls to the FPTAS, each on polynomial by Lemma~\ref{lem:polynomailguess}, and one call to $A_\varepsilon$, which is polynomial and $\varepsilon$. Hence, for fixed $\mu$, $\varepsilon$, and $k$, the running time is polynomial.
\end{proof}

In the failure-case, the rounding of the grouping costs less than one phase. Choosing $k=mT-1$ guarantees $OPT_0(I)\geq T$ (dichotomy corollary), so this phase is a multiplicative loss of at most $\frac{m-1}{mT}$, and the ratio against $OPT_0$ is $1+\varepsilon+\frac{1}{T}$ on every instance.

\begin{corollary}
\label{cor:vl-batch}
Let $m\geq1$ be a constant, $0<\varepsilon\leq 1$ and $T\geq1$ with $mT\geq 2$. With $k=mT-1$ guesses, \textsc{G-APTASM} runs in polynomial time and returns, on every instance $I$, a feasible schedule with at most $\big(1+\varepsilon+\frac1T\big)OPT_0(I)$ phases. For $m=1$ (so $T=k+1$) this is Corollary~\ref{cor:vl-one}.
\end{corollary}
\begin{proof}
Apply the Theorem. If a guess succeeds, the schedule has at most $OPT_0(I)$ phases. Otherwise $BP(I)\geq k+1=mT$ by the dichotomy corollary, so $OPT_0(I)=\lceil\frac{BP(I)}{m}\rceil\geq T$ (Proposition~\ref{prop:bp}) and $\frac{m-1}{m}\leq\frac{m-1}{mT}OPT_0(I)$. With $r=1+\varepsilon+\frac{1}{mT}$, the Theorem gives $\textsc{G-APTASM}(I)\leq\big(1+\varepsilon+\frac{1}{mT}+\frac{m-1}{mT}\big)OPT_0(I)=\big(1+\varepsilon+\frac{1}{T}\big)OPT_0(I)$. For $T$ a constant chosen by user, $m$ considered as constant, the number of guesses is equal to $k=mT-1$ and is constant, so the running time is polynomial.
\end{proof}

\begin{remark}
As for one machine (remark on \textsc{FFD} at the end of Section~\ref{sec:small-one}), the Fallback scheme $A_\varepsilon$ can be replaced by \textsc{FFD}, which is much cheaper. By Dósa's bound~\cite{Dosa07}, $r=\frac{11}{9}+\frac{6}{9(k+1)}$ and the proof of the Theorem is unchanged. With $k=mT-1$ the ratio against $OPT_0$ is $\frac{11}{9}+\frac{6}{9mT}+\frac{m-1}{mT}=\frac{11}{9}+\frac1T\big(1-\frac1{3m}\big)$, on every instance.
\end{remark}

\newpage

\section{Conclusion and perspectives}\label{sec:conclusion}

In this paper, we studied the non-preemptive scheduling of independent
tasks on $m$ identical machines supplied only by solar panels and by a
battery, with the objective of minimizing the number of day/night
phases. Without battery, the problem is \textsc{Bin Packing}. We viewed
the battery as a resource augmentation, and we asked whether, and how
much, it allows going below the barriers of \textsc{Bin Packing}. We
gave a mixed integer linear programming formulation for a general
battery, and we drew a complexity map according to the capacity of the
battery, its efficiency and the number of machines.

The answer depends mainly on the efficiency of the battery. With a
lossy battery, the battery does not help in the worst case, whatever
its capacity: the problem remains NP-hard even when the optimum uses
two phases on one machine, or a single phase on $m\geq2$ machines, and
an algorithm that ignores the battery reaches the best possible ratios,
$\frac32$ and $2$. With a lossless battery, the capacity becomes the key
parameter: a battery 
with a capacity of at least $\frac{(m+1)^2}{4m}$ times the longest task
makes the greedy algorithm \ASAP optimal.
When all the daylight periods have the same duration ($D_k=D$), we can use \textsc{Bin Packing} algorithms and design 
polynomial approximation algorithms
whose ratio against the optimum without battery is arbitrarily close
to~$1$. In this setting, even a small battery breaks the barriers of
\textsc{Bin Packing}.

This work opens several perspectives.

\emph{Closing the complexity map.} The complexity of the lossless
problem with a small battery remains open: the problem is polynomial
for a large battery and NP-hard without battery, and the threshold
between these two regimes is unknown. 
In particular, it would be interesting to know from which battery
capacity the complexity of the problem changes from $\mathrm{NP}$-Hard 
to $\mathrm{P}$.

\emph{Sizing the battery.} The battery is expensive, and its
manufacturing has its own environmental cost. A natural sequel to this work is therefore the dual problem: 
given a number of phases, what is the smallest battery that completes all the tasks within this number of phases ?
Appendix~\ref{appendix:dualproblem} gives preliminary results. This problem 
admits no approximation algorithm with a finite ratio unless
$\mathrm P=\mathrm{NP}$, and even when the tasks are already assigned to the phases, finding the order of the phases that minimizes the capacity is NP-hard, since it is the Stock Size Problem~\cite{KellererKRW98}. This second difficulty only concerns phases that are given. Designing the phases so that they are easy to order is a way around it. Another direction is to size the battery jointly with the solar panels, as in standalone data
centers~\cite{HaddadDNPPRSV21}.

\emph{Other objectives and experiments.} Minimizing the number of phases
corresponds to completing a batch of tasks as soon as possible. Other
objectives, such as the sum of completion times, the throughput under
deadlines, or the energy wasted, deserve to be studied in the same
framework. Finally, an experimental evaluation on real solar production
traces and computing workloads, using the MILP as a reference and the
algorithms of this paper as heuristics, would measure the benefit of a
battery in practice, beyond the worst case.

\section*{Acknowledgment}

This work was partly supported by the French Research Agency
under the project \href{https://doi.org/10.67599/ANR-25-CE25-2651}{SOCLOUD} (ANR-25-CE25-2651) and the \href{https://doi.org/10.67599/ANR-17-EURE-0002}{EIPHI} Graduate School (ANR-17-EURE-0002).

\newpage

\bibliography{battery}

\newpage
\appendix
\section{The dual problem: minimizing the battery size}
\label{appendix:dualproblem}

In this paper, the battery is given and we minimize the number of phases. Here, conversely, the number $K$ of phases is given and we look for the smallest capacity $B^*(K)$ for which a feasible schedule with a cost at most $K$ phases exists. Same as previous sections, this section refers to Section~\ref{sec:simplified}: every task satisfies $p_j\leq D$, all days and all nights last at least $\pmax$, and $\eta_c=\eta_d=\eta$. This problem is hard even to approximate.

\begin{proposition}[No approximation]\label{prop:dual-noapprox}
Deciding whether $B^*(K)=0$ is NP-hard, already for $m=1$. Hence, unless $\mathrm P=\mathrm{NP}$, no polynomial-time algorithm returns, on every instance, a schedule with $K$ phases whose capacity is at most $\rho\times B^*(K)$, whatever the finite ratio $\rho$.
\end{proposition}
\begin{proof}
By Proposition~\ref{prop:bp}, $B^*(K)=0$ iff $OPT_0(I)\leq K$ iff $BP(I)\leq mK$, which is \textsc{Bin Packing} with $K$ bins when $m=1$. An algorithm with a finite ratio $\rho$ returns capacity $0$ when $B^*(K)=0$, and a capacity at least $B^*(K)>0$ otherwise. It would therefore decide whether $B^*(K)=0$.
\end{proof}

\subsection{Reordering the phases}\label{sec:reorder}

In this subsection $m=1$ and $\eta=1$. Suppose that the tasks are already assigned to the $K$ phases, so that the load $\ell_i\leq 2D$ (with $D\leq N$) of each phase (the total processing time of its tasks) is known. The only remaining choice is the order of the phases. Phase $i$ changes the battery level by $v_i=D-\ell_i\in[-D,D]$. It is a \emph{surplus} phase if $v_i>0$ (it stores $v_i$ in battery) and a \emph{deficit} phase if $v_i<0$ (it needs a level of energy in battery of at least $|v_i|$ when it starts). For an order $\sigma$ and a capacity $B$, the level after the $i$-th phase is $b_i=\min\big(B,\,b_{i-1}+v_{\sigma(i)}\big)$ with $b_0=0$ (the energy beyond $B$ is lost), and $\sigma$ is \emph{feasible} if $b_{i-1}+v_{\sigma(i)}\geq 0$ for all $i$. \emph{Reordering} phases is to find a feasible order with the smallest possible capacity $B$.

The order matters. With four phases of balances $+3,+3,-3,-3$ and $B=3$, the order $+3,-3,+3,-3$ is feasible. The order $+3,+3,-3,-3$ is not: the second surplus is lost because the battery is full, and the last deficit cannot be paid.

If $\sum_iv_i=0$, no energy can be lost, since the energy stored cannot exceed the sum of the surpluses, which is the energy consumed. The capacity needed by $\sigma$ is then the largest prefix sum $\max_i\sum_{j\leq i}v_{\sigma(j)}$, and every prefix sum must be nonnegative. This is exactly the \emph{Stock Size Problem} of Kellerer, Kotov, Rendl and Woeginger~\cite{KellererKRW98}, who show that it is NP-hard.

\begin{lemma}\label{min-size-battery-np-hard}
Given $K$ phases and a capacity $B$, it is NP-hard to decide whether the phases can be ordered so that capacity $B$ suffices, even if $\sum_i v_i=0$~(directly from \cite{KellererKRW98}).
\end{lemma}

\end{document}